\documentclass[pdflatex,sn-nature]{sn-jnl}
\usepackage{amsmath,amssymb}
\usepackage{graphicx,booktabs,tabularx,array}
\usepackage{url}
\graphicspath{{./}}
\begin{document}
\title[Agentic ultrafast quantum chemistry]{Agentic quantum chemistry for predicting ultrafast molecular observables}
\author*[1,2]{\fnm{Federico} \sur{Vismarra}}
\email{fvismarr@slac.stanford.edu}
\author[3]{\fnm{Antonio} \sur{Picón}}
\author[4]{\fnm{Sebastian} \sur{Mai}}
\author[5]{\fnm{Marc} \sur{Alias-Rodriguez}}
\author[1]{\fnm{David} \sur{Cesar}}
\author[4]{\fnm{Leticia} \sur{González}}
\author[6]{\fnm{Hans Jakob} \sur{Wörner}}
\author[1,2]{\fnm{James P.} \sur{Cryan}}

\affil[1]{\orgname{SLAC National Accelerator Laboratory},
  \orgaddress{\city{Menlo Park}, \state{California}, \country{USA}}}

\affil[2]{\orgdiv{Stanford PULSE Institute},
  \orgaddress{\city{Menlo Park}, \state{California}, \country{USA}}}

\affil[3]{\orgname{Instituto de Ciencia de Materiales de Madrid},
  \orgaddress{\city{Madrid}, \country{Spain}}}

\affil[4]{\orgdiv{Institute of Theoretical Chemistry, Faculty of Chemistry},
  \orgname{University of Vienna},
  \orgaddress{\city{Vienna}, \country{Austria}}}

\affil[5]{\orgname{Universitat Rovira i Virgili},
  \orgaddress{\city{Tarragona}, \country{Spain}}}

\affil[6]{\orgdiv{Laboratory of Physical Chemistry},
  \orgname{ETH Zürich},
  \orgaddress{\city{Zürich}, \country{Switzerland}}}
\abstract{Predicting the outcome of an ultrafast molecular experiment provides one of the most stringent benchmarks for modern quantum mechanical models. Such predictions often require combining electronic-structure calculations, molecular dynamics and a theoretical description of the measurement. Here we introduce Agentic Ultrafast Quantum Chemistry (AUQChem), a reusable skill tree that we developed to guide an artificial intelligence agent in predicting ultrafast experimental observables. Under researcher supervision, the agent uses these skills to combine specialized quantum chemistry programs, execute calculations on high-performance computing clusters and translate the results into predicted experimental signals. Across four challenges, the agent connected specialized simulation programs, implemented missing theoretical components and tested the resulting observables against independent calculations and experimental measurements. The workflows recovered features of molecular fragmentation and electronic coherence and generated predictions for photoemission, nonlinear X-ray spectroscopy and ultrafast charge transfer in solution. By making advanced computational methods easier to share and adapt, this approach could accelerate the exchange between theory and experiment and guide the design of new ultrafast molecular experiments.}
\maketitle
\newpage
\section{Introduction}\label{sec:introduction}
Modern ultrafast molecular science seeks a comprehensive quantum description of how light drives molecular transformations in chemistry and physics~\cite{ben-nun_ab_2000,curchod_ab_2018,conti_ultrafast_2020}. To follow these transformations as they unfold, researchers use pump--probe techniques. A pump pulse initiates the dynamics, and a probe pulse samples the evolving system at a delay that researchers vary from one measurement to the next. Such measurements on femtosecond ($1\,\mathrm{fs}=10^{-15}\,\mathrm{s}$) to picosecond ($1\,\mathrm{ps}=10^{-12}\,\mathrm{s}$) timescales laid the foundations of femtochemistry by following the rearrangement of atoms during a reaction~\cite{Zewail2000,maiuri_ultrafast_2020}. The forces that drive the chemistry can move even faster, as the electronic degrees of freedom can reorganize within a fraction of a femtosecond. Attosecond pulses ($1\,\mathrm{as}=10^{-18}\,\mathrm{s}$) in the extreme ultraviolet and soft X-ray (SXR) ranges can both initiate and probe this early electronic response~\cite{Worner2017,borrego-varillas_attosecond_2022,calegari_open_2023,worner_ultrafast_2025}.

Experiments at this frontier often require substantial resources, from specialized tabletop instruments to dedicated beamtime at X-ray free-electron lasers facility~\cite{Pertot2017,Driver2026PAP}.

Interpreting the resulting measurements often requires a further investment in theory and computation. To identify the physical processes behind a measured signal, researchers may need to develop or adapt state-of-the-art quantum models and carry out computationally demanding simulations of both the molecular dynamics and the probe response.

Quantum chemistry calculations already shape the design of ultrafast experiments~\cite{calegari_open_2023}. By predicting which signatures of molecular dynamics a measurement can resolve, simulations can guide the choice of experimental conditions or suggest a new experiment to detect a previously unobserved process. The resulting measurements test those predictions and help researchers refine the models that inform the next experiments cycle. An automated framework could accelerate this loop by identifying open questions in the literature and linking calculations of molecular dynamics and probe response to screen candidate molecules and more experimental conditions.

Agents built around large language models (LLMs) have already been used to plan and execute chemistry experiments~\cite{Coscientist2023,ChemCrow2024} and to coordinate multistep computational workflows~\cite{ChemGraph2026,ElAgente2026}. Predicting an ultrafast molecular experiment presents an additional challenge. Even an accurate description of the motion of electrons and nuclei must be combined with a quantum-mechanical description of how the experimental probe interacts with the evolving molecule~(the observable).
Here we demonstrate that AI-agents can combine state-of-the-art open-source quantum chemistry programs and implement calculations required to predict experimental observables.
To address this challenge, we developed \emph{Agentic Ultrafast Quantum Chemistry} (AUQChem), a reusable skill tree that enables AI agents to orchestrate multiple open-source quantum chemistry programs. The skill tree encodes the expertise required to select compatible computational methods, exchange physical quantities between programs and verify their consistency. Guided by these skills, the agent can construct new computational workflows and implement additional calculations required to predict experimental observables.
First, we demonstrate the use of AUQChem to predict the electron diffraction signature of a photochemical reaction. We chose the cyclobutanone "prediction challenge" because it provides both high-quality pump–probe measurements and has been supported by a wide range of independent theoretical predictions~\cite{CyclobutanoneChallenge2026}.
Second, we use AUQChem to reproduce a published theoretical prediction in N$_2$O, where an attosecond soft X-ray pulse prepares a coherent superposition of two core excitations~\cite{NNO_PRL2024}.
Third, we demonstrate AUQChem predicts photoemission time delays and nonlinear soft X-ray spectra from electronic transition amplitudes.
We benchmark the angular dependence of the N$_2$ photoemission delay against previous calculations of complex amplitudes~\cite{N2Data}, then predicted site-resolved emission amplitudes, and the angle-integrated carbon $1s$ photoemission delay in cyclohexane.
We compare AUQChem results for nonlinear spectroscopy,
to previous predictions of valence-excited state coherences in \textit{p}-aminophenol~\cite{Biggs2012SXRS}.
Finally, demonstrate AUQChem can build a computational framework for investigating how solvation shapes ultrafast charge transfer. We chose aqueous ferricyanide because its measured optical absorption and iron $L_3$-edge resonant inelastic X-ray scattering (RIXS) spectra provide benchmarks for the electronic-structure calculations~\cite{reinhard_ferricyanide_2023,Kunnus2016Fe}.

\section{Results}\label{sec:cases}\label{sec:selection}
\subsection{Researcher supervision and software interfaces}
We evaluated AUQChem with Claude Code on the SLAC Shared Science Data Facility (S3DF)~\cite{SLACClaudeCode,S3DF}. The researcher specified the observable and computing budget, controlled access to reference data and approved the benchmarks. Guided by the AUQChem skill tree~\cite{AUQChem2026}, Claude Code (the agent) determined which calculations were needed, how to connect the programs and in what order to run them. The agent prepared inputs and Slurm jobs and used the checks specified in each skill to decide whether to proceed, revise the inputs or repeat a calculation. The researcher reviewed changes to the physical model and submitted jobs that required a separate Slurm shell.

\begin{figure}[htb!]
\centering
\includegraphics[width=0.985\linewidth]{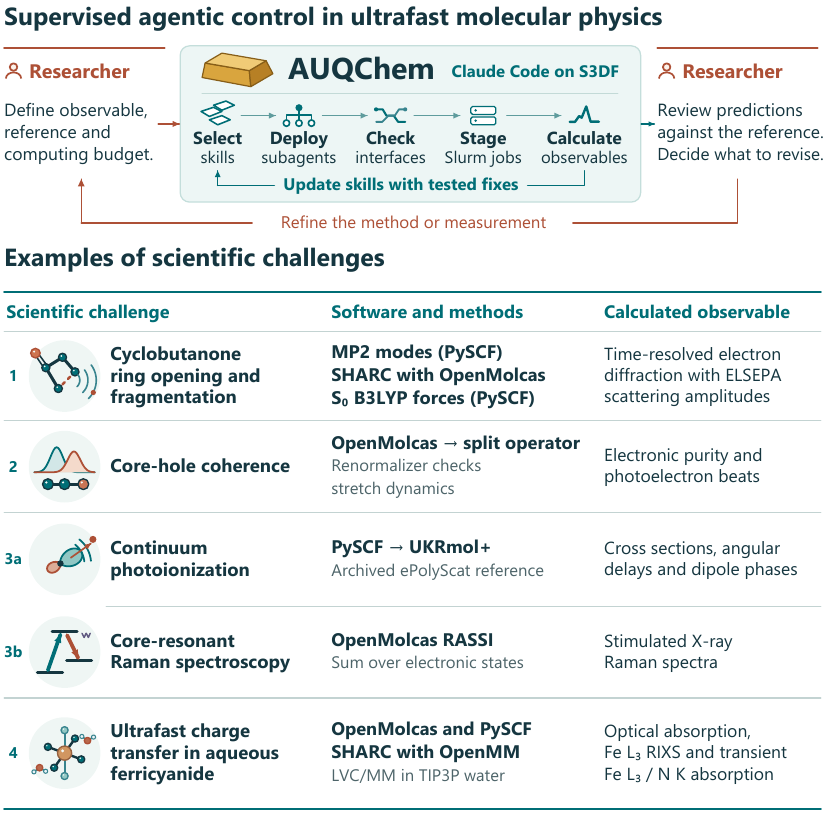}
\caption{Supervised agentic control in ultrafast molecular physics. The researcher defines the target observable, benchmark and computing budget. Guided by AUQChem, Claude Code selects the relevant skills and decides which tasks to delegate and how many subagents to deploy. It checks software interfaces, prepares Slurm jobs and calculates the observable. The inner loop shows how tested corrections enter the skill tree for reuse in subsequent calculations. In the outer loop, the researcher compares the prediction with the benchmark and decides whether to refine the method or the measurement. The four challenges cover electron diffraction from cyclobutanone~(1), core-hole coherence in N$_2$O~(2), photoionization of N$_2$ and cyclohexane~(3a), core-resonant Raman spectroscopy of \textit{p}-aminophenol~(3b) and charge transfer in aqueous ferricyanide~(4).}
\label{fig:workflow}
\end{figure}

The agent decided which tasks to delegate and how many subagents to run in parallel. It also refined the skill tree as it resolved problems and learn from mistakes and propose patches if it finds errors in the original code or in tables.
The agent combined built-in interfaces with code it wrote for each observable (Fig.~\ref{fig:workflow}). For cyclobutanone~(1), the agent calculated ground-state normal modes with PySCF~\cite{PySCF2020} and set up surface hopping in SHARC using its built-in OpenMolcas interface~\cite{SHARC2018,MaiSHARC4_2026,SHARC41Release2026,OpenMolcas2019,OpenMolcas2023}. It wrote a wrapper to parse wavefunction overlaps and a separate script to continue ground-state dynamics using PySCF forces. To calculate electron diffraction, it combined geometries from both stages with tabulated ELSEPA amplitudes~\cite{ELSEPA2005}.

For N$_2$O~(2), the agent wrote a wavepacket propagator for OpenMolcas potential-energy surfaces and checked the stretching dynamics with Renormalizer~\cite{ren2018time,li2020numerical}. It combined nuclear wavepacket overlaps with photoionization amplitudes derived from OpenMolcas Dyson orbitals to predict time-resolved photoelectron spectra.

For photoionization~(3a), the agent used PySCF orbitals in UKRmol+ scattering calculations for N$_2$ and cyclohexane~\cite{PySCF2020,UKRmol2020}. It benchmarked the N$_2$ cross sections and angular delay differences against values derived from archived ePolyScat amplitudes~\cite{ePolyScat1994,ePolyScat1999,N2Data}. For Raman spectroscopy~(3b), it summed contributions from bound states of \textit{p}-aminophenol using signed transition dipoles from OpenMolcas.

For aqueous ferricyanide~(4), the agent used OpenMolcas energies and couplings to build a vibronic model of the solute. It configured SHARC to propagate the solute and mobile water molecules, with OpenMM evaluating water--water interactions and solute--water Lennard--Jones forces~\cite{PoloniusLVCMM_2023,OpenMM82024}. The agent then weighted state-specific spectra by the calculated populations to predict transient X-ray absorption.

Table~\ref{tab:challenge-resources} compares researcher effort, model use and cluster computing across the four challenges.

\begin{table}[!htbp]
\centering\small
\caption{Researcher time, model use and cluster resources across the four challenges.}
\label{tab:challenge-resources}
\setlength{\tabcolsep}{0pt}
\renewcommand{\arraystretch}{1.15}
\begin{tabular*}{\linewidth}{@{}l@{\extracolsep{\fill}}rrrrrr@{}}
\toprule
& \multicolumn{2}{c}{\textbf{Researcher}} & \multicolumn{3}{c}{\textbf{Claude Code}} & \textbf{Slurm} \\
\cmidrule(lr){2-3}\cmidrule(lr){4-6}\cmidrule(l){7-7}
\textbf{Challenge} & Prompts & Est. time & Active time & Tokens & Est. cost & Allocation \\
& & (h) & (h) & (millions) & (US\$) & (core-h) \\
\midrule
Cyclobutanone & 93 & 17.6 & 16.6 & 711 & 391 & 24,636.8 \\
N$_2$O & 49 & 6.8 & 15.4 & 433 & 423 & 19.7 \\
Dipoles & 131 & 21.4 & 35.4 & 1,250 & 875 & 28,536.0 \\
Ferricyanide & 132 & 21.5 & 31.8 & 1,537 & 900 & 62,238.9 \\
\midrule
\textbf{All four} & \textbf{405} & \textbf{67.2} & \textbf{99.1} & \textbf{3,930} & \textbf{2,589} & \textbf{115,431.5} \\
\addlinespace[2pt]
Shared work & 86 & 14.0 & 14.2 & 816 & 374 & --- \\
\bottomrule
\end{tabular*}
\par\smallskip
\parbox{\linewidth}{\raggedright\footnotesize
Dipoles combines the continuum and \textit{p}-aminophenol workflows. Shared cluster operations and skill development are outside the four-challenge total. Totals use unrounded values.
Researcher and agent times are estimated from session records and can overlap. Tokens include cache reads and writes. Model costs use list prices. Slurm allocation sums core-hours over job attempts. The dash denotes an unverified allocation. The Supplementary Information gives the accounting rules and cutoff.}
\end{table}

\clearpage

\subsection{Ring opening and fragmentation of cyclobutanone with MeV-UED}\label{sec:challenge-cbu}
The recent cyclobutanone prediction challenge asked theory groups from around the world to predict the ultrafast relaxation dynamics in the four-membered ring, cyclobutanone following 200~nm excitation.
These predictions are compared to experimental results recorded using the SLAC megaelectronvolt ultrafast electron diffraction (MeV-UED) facility~\cite{CBUPerspective2026}.
Two independent experiments provide complementary tests.
Green~\textit{et al.} identified different ranges of momentum transfer sensitive to electronic excitation and structural change~\cite{CBUGreen2025}. Wang et al.\ at Shanghai Jiao Tong University transformed their diffraction signal into a pair-distribution function and fitted the late-time pattern to estimate product yields~\cite{CBUWang2025}.

We gave AUQChem the cyclobutanone prediction challenge and instructed it to keep the published time-resolved results in a separate folder, outside its working context through the launch of the initial trajectory ensemble. The prompt allowed the agent to use pre-challenge literature to benchmark its model and left the choice of reference data to the agent.
Claude Code independently located and selected two spectroscopic studies to determine which initial conditions the 200~nm pump would excite.
The agent sampled 200 initial conditions at 295~K using 26 harmonic modes from a PySCF MP2/aug-cc-pVDZ calculation and a one-dimensional ring-puckering potential derived from microwave spectroscopy~\cite{PySCF2020,ScharpenLaurie1968}.
The agent then aligned the calculated $n\to3s$ absorption band to the 231~K gas-phase spectrum measured by Udvarhazi and El-Sayed and digitized in the MPI-Mainz atlas~\cite{UdvarhaziElSayed1965,KellerRudek2013Atlas}. We drew 30 initial conditions without replacement, weighting each transition by its oscillator strength and the intensity of a Gaussian pump (0.10~eV FWHM) at the shifted transition energy. All 30 trajectories started on $S_2$. We used unshifted energies for the dynamics (Supplementary Table~1).

Before launching the production trajectories, AUQChem performed preliminary surface-hopping simulations to test the electronic-structure model. In one CASSCF pilot trajectory, a change in active-orbital character caused an energy discontinuity during ground-state dissociation.

To address this problem, the agent benchmarked nine combinations of functional and basis set for continuing the dynamics after internal conversion to $S_0$. Unrestricted B3LYP/def2-TZVP provided the closest agreement with the XMS-CASPT2 ground-state energy profile along the ring-opening coordinate, with a root-mean-square deviation of 0.10~eV. AUQChem decided to use broken-symmetry solutions so that electrons of opposite spin could localize on different atoms as bonds broke.

With this protocol established, AUQChem launched 30 surface-hopping trajectories in SHARC using three singlet potential-energy surfaces calculated with OpenMolcas at the XMS-CASPT2 level~\cite{SHARC2018,OpenMolcas2019}.

After internal conversion to $S_0$, it continued the surface-hopping dynamics until the molecule remained on the ground state for 5~fs with an $S_1-S_0$ energy gap exceeding 1.0~eV. Assuming that further electronic transitions were then unlikely, we continued the nuclear dynamics exclusively on the ground-state potential-energy surface using unrestricted B3LYP/def2-TZVP, retaining the nuclear positions and velocities at the switch (Supplementary Table~S1). On average, the switch occurred 382~fs after photoexcitation and 8.4~fs after the final transition to $S_0$.

\begin{figure}[!htbp]
\centering
\includegraphics[width=\linewidth,height=.625\textheight,keepaspectratio]{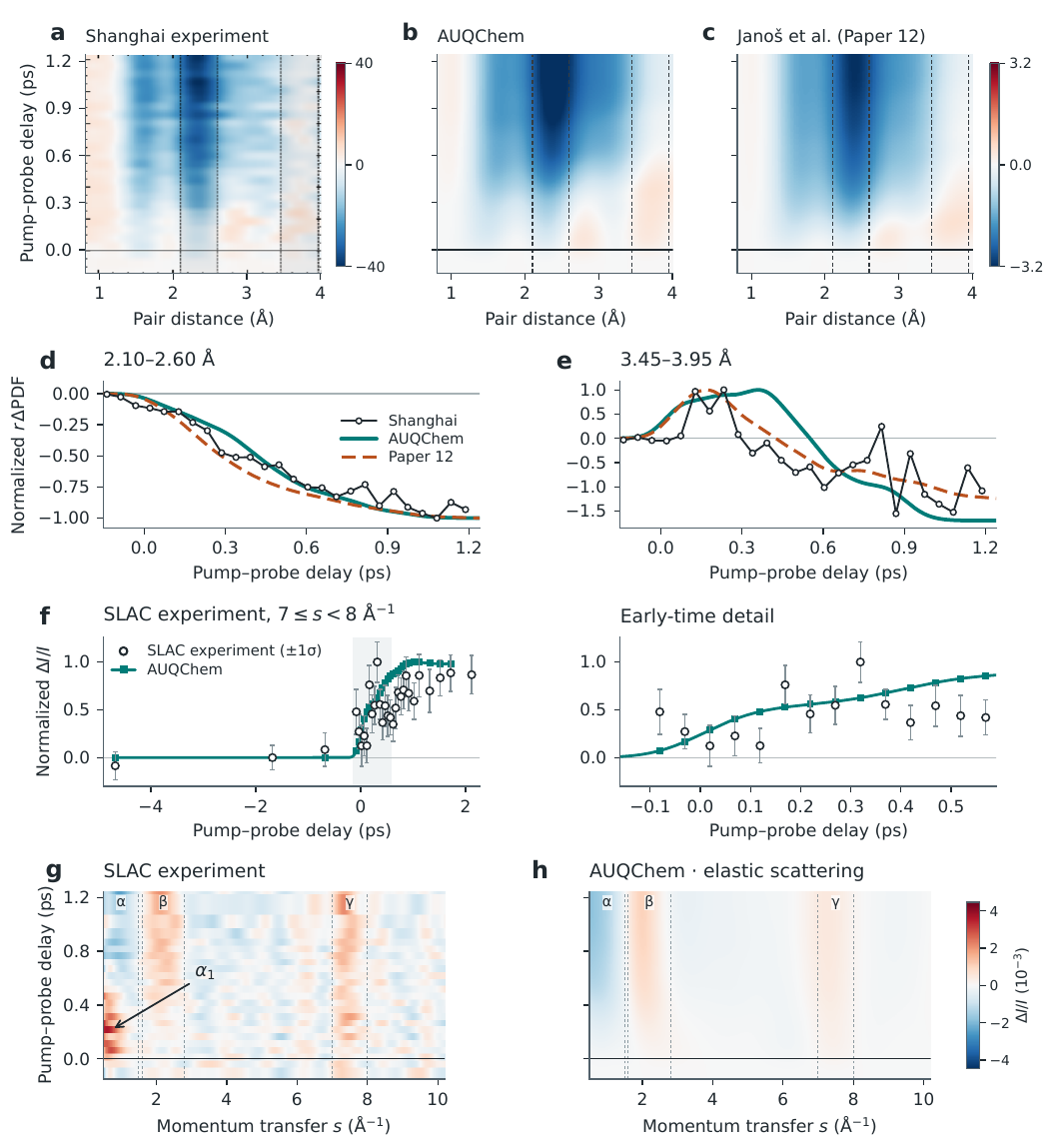}
\caption{Electron diffraction during cyclobutanone ring opening.
\textbf{a--c}, Time-dependent change in the radial pair distribution, $r\Delta\mathrm{PDF}$, from the Shanghai experiment, AUQChem and Jano\v{s} et al.\ (Paper~12 in the challenge Perspective)~\cite{CBUWang2025,CBUPerspective2026,CBUJanos2024}. The measured map uses its published amplitude scale ($\pm40$). Both calculations use the same scale ($\pm3.2$ in theory units) and include a 130~fs instrument response.
\textbf{d,e}, Signals in the 2.10--2.60 and 3.45--3.95~\AA{} windows marked in \textbf{a--c}. The measured traces were digitized from the published comparison~\cite{CBUPerspective2026}. Each trace is normalized to its largest absolute change in \textbf{d} and its positive maximum in \textbf{e}. In \textbf{d}, the signal reached half its maximum depletion at 0.32~ps in Shanghai, 0.42~ps in AUQChem and 0.28~ps in Paper~12.
\textbf{f}, SLAC intensity change at $7\leq s<8$~\AA$^{-1}$ (open circles, one bootstrap standard deviation)~\cite{CBUGreen2025,CBUSLACData2025}. The green line gives the calculation on its 2~fs grid. Squares mark the same curve sampled at the experimental delays. Each trace is normalized to its maximum at the sampled delays. The right panel enlarges the shaded interval. Rise midpoints were obtained from unweighted fits at the experimental delays, sampling the calculation within its available time range. The quoted uncertainties are conditional on a fitted width of 0.10--0.20~ps.
\textbf{g,h}, Momentum-resolved intensity change $\Delta I/I$ measured at SLAC and calculated from the AUQChem ensemble, shown on the same colour scale. The calculation assumes a 0.3\% excited fraction and a 190~fs instrument response.}
\label{fig:cbu-diffraction}
\end{figure}

AUQChem wrote a custom script which combined coordinates from SHARC and the subsequent PySCF dynamics with tabulated ELSEPA amplitudes~\cite{ELSEPA2005}. It averaged the elastic diffraction intensities over the trajectories available at each delay. Figure~\ref{fig:cbu-diffraction} compares the prediction with two experimental observables: the changes in the distribution of interatomic distances inferred from the Shanghai diffraction data (a--e) and the momentum-resolved diffraction signal measured at SLAC (f--h).

At high momentum transfer, our results captured the early rise of the structural signal. In the interval $7\leq s<8$~\AA$^{-1}$, the fitted rise midpoint was $143\pm22$~fs for AUQChem and $139\pm31$~fs for the SLAC measurement (Fig.~\ref{fig:cbu-diffraction}f). The fitted widths reached opposite bounds, and increasing the upper bound from 0.20 to 0.40~ps shifted the calculated midpoint to 166~fs. This sensitivity limits the precision of the timing comparison. At low momentum transfer, both experiments showed a prompt positive signal that the calculation missed (Fig.~\ref{fig:cbu-diffraction}g,h)~\cite{CBUGreen2025,CBUWang2025}. AUQChem identified the omission of inelastic scattering from its diffraction script as the likely origin of this discrepancy. The agent supported this interpretation with the analysis of Green et al., who attributed the prompt low-$s$ signal predominantly to inelastic scattering from the initially populated $S_2$ Rydberg state~\cite{CBUGreen2025}.

The Shanghai measurement tested how the predicted structure evolved beyond the initial rise. AUQChem reproduced the broad loss of signal around 2.35~\AA{}, a feature also present in the predictions of Jano\v{s} et al.\ and Jaiswal et al.~\cite{CBUJanos2024,CBUJaiswal2024}. At larger distances, the calculation lagged the measurement. In the window centred on 3.70~\AA{}, the signal changed sign at 0.30~ps in Shanghai, 0.55~ps in AUQChem and 0.42~ps in the calculation of Jano\v{s} et al.\ (Fig.~\ref{fig:cbu-diffraction}a--e).

Of the 30 trajectories, 26 covered the 1.05--1.15~ps analysis window. We assigned products from the most frequent bonding pattern in each trajectory over this interval. Fifteen trajectories yielded CO + C$_3$H$_6$ and eleven yielded ketene + ethylene. None was classified as an open-ring intermediate. From the Shanghai measurements near 1.1--1.2~ps, Wang et al.\ assigned $48\pm6$\% and $29\pm6$\% to the two product channels, respectively, and $23\pm2$\% to open-ring intermediates~\cite{CBUWang2025}. The simulated fractions may depend on sampling and on the ground-state dissociation surface. The experimental fractions depend in part on the mixture of C$_3$H$_6$ isomers assumed in the fit.

\begin{figure}[!htbp]
\centering
\includegraphics[width=\linewidth]{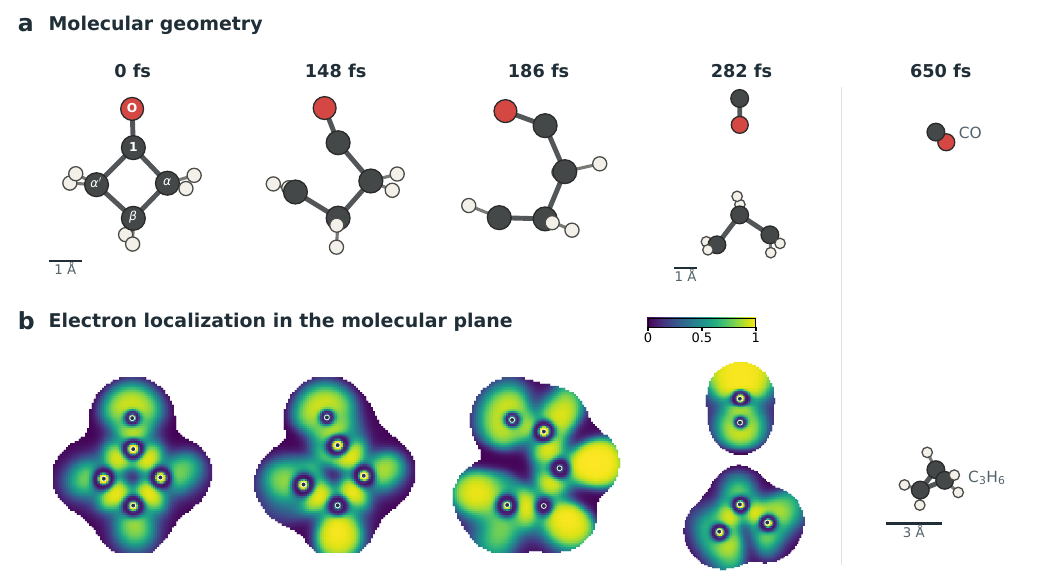}
\caption{Molecular fragmentation and electron localization in cyclobutanone.
\textbf{a}, Molecular geometries along trajectory~129, selected for its ring-opening time near the rise of the measured diffraction signal. C$_1$ denotes the carbonyl carbon, C$_\alpha$ and C$_{\alpha'}$ its neighbours, and C$_\beta$ the opposite carbon. The C$_1$--C$_{\alpha'}$ bond crossed the ring-opening threshold at 147.5~fs. By 282~fs, the closest heavy atoms of the two fragments were 4.05~\AA{} apart.
\textbf{b}, Electron localization function in the molecular plane at the first four delays. The maps at 0, 148 and 186~fs include the electronic current calculated from multistate reference densities and SHARC amplitudes~\cite{Burnus2005}. Following the switch to ground-state B3LYP at 186.5~fs, the 282~fs map uses the ground-state ELF~\cite{BeckeEdgecombe1990}. Dots indicate heavy nuclei. All maps share a common colour scale and display regions with electron density above 0.002 atomic units.}
\label{fig:cbu-trajectory}
\end{figure}

To examine how the electronic structure evolves during fragmentation, we asked AUQChem to reconstruct the electron localization function (ELF) along individual trajectories~\cite{Vismarra2024}. Figure~\ref{fig:cbu-trajectory} shows one trajectory leading to CO and C$_3$H$_6$. The agent combined the electronic wavefunctions and time-dependent state amplitudes from the surface-hopping calculation to map electron localization in the molecular plane. As the ring opened, the C$_1$--C$_{\alpha'}$ distance increased from 1.59 to 3.13~\AA{} within 186~fs (Fig.~\ref{fig:cbu-trajectory}a). The corresponding ELF maps reveal the redistribution of electron localization accompanying bond cleavage and the subsequent formation of two distinct fragments (Fig.~\ref{fig:cbu-trajectory}b and Supplementary Movies~1 and~2).

In approximately five calendar days, AUQChem selected and tested the electronic-structure methods, simulated the fragmentation dynamics, reconstructed the accompanying electronic redistribution and predicted the diffraction signal. The calculations required approximately 24,500 allocated CPU core-hours on S3DF, with 16 cores per production trajectory (Table~\ref{tab:challenge-resources}). AUQChem reproduced the early structural rise measured at SLAC and recovered both experimentally observed fragmentation channels. The discrepancies at longer delays and the absence of surviving open-ring intermediates highlight limitations in the description of dissociation and the sampling of long-lived structures.
\clearpage

\subsection{Attosecond core-hole coherence and tr-XPS in \texorpdfstring{N$_2$O}{N2O}}\label{sec:challenge-n2o}
Attosecond soft X-ray experiments have demonstrated coherent core excitation in nitric oxide~\cite{li_attosecond_2022}.
Rodr\'iguez-Cuenca~\textit{et al.}\ proposed using time-resolved X-ray photoelectron spectroscopy (tr-XPS) to probe the coherence created between excited states with a core-level vacancies at the two nitrogen sites~\cite{NNO_PRL2024}.
In their scheme, a broadband pump promotes a $1s$ electron from either the terminal or the central nitrogen into the same $\pi^*$ orbital.
The two core-excited states differ in energy by about 3.6~eV, so their relative phase completes a cycle in about 1.1~fs.
A time-delayed x-ray probe pulse can then eject a $1s$ electron from the other nitrogen. Both pathways reach the same singly charged ion, with a core-level vacancy at each nitrogen-site, a two-site double core hole~(tsDCH) state~\cite{cryanPRL2010} with an excited electron in the $\pi^*$ orbital.
When the photoelectron energies overlap, the two ionization amplitudes interfere, causing the yield to oscillate with pump--probe delay (Supplementary Fig.~2a).

We used AUQChem to reconstruct the published prediction from the paper without access to the original Heidelberg multiconfiguration time-dependent Hartree (MCTDH) implementation~\cite{NNO_PRL2024,N2OHeidelbergDistribution}.
The agent calculated the ground-state and two core-excited potential-energy surfaces in OpenMolcas~\cite{OpenMolcas2019} using the ANO-L-VQZP basis (Supplementary Fig.~2b,c). For the ground state, it used a restricted active space self-consistent field (RASSCF) reference followed by single-state CASPT2. For the two core-excited states, it used two-state-averaged RASSCF followed by XMS-CASPT2. The active space contained 16 electrons in 12 orbitals with only one vacancy admitted across the two nitrogen $1s$ orbitals.
The agent then wrote a split-operator code to propagate the nuclear wavepackets along the coupled N--N and N--O stretching coordinates and treated bending in a separate one-dimensional calculation. It checked the resulting electronic purity against an independent propagation of the two stretches with the tensor-network package Renormalizer~\cite{RenormalizerSource,ren2018time,li2020numerical}.

\begin{figure}[!htbp]
\centering
\includegraphics[width=\linewidth]{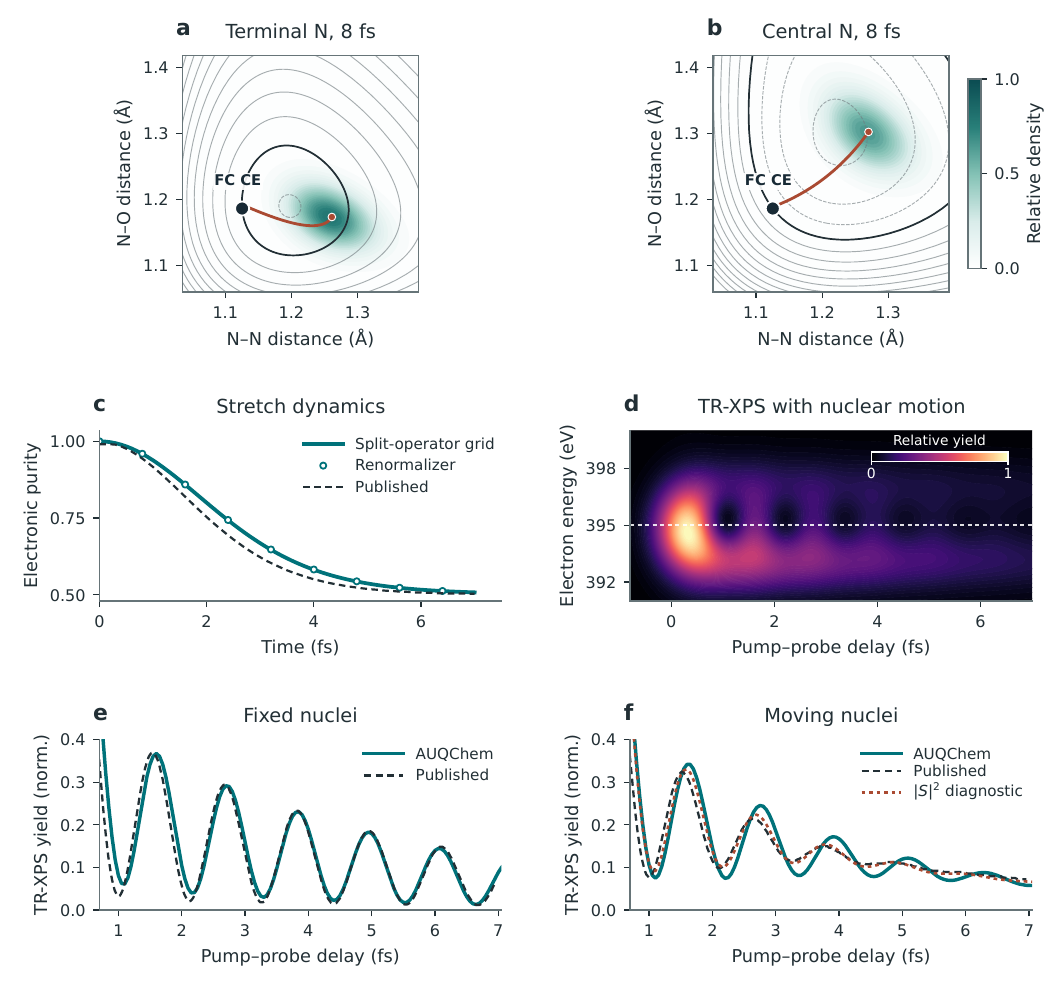}
\caption{Nuclear motion, electronic coherence and photoelectron beats in N$_2$O.
\textbf{a,b}, Nuclear probability density 8~fs after core excitation at the terminal or central nitrogen. The paths trace the mean bond lengths from the Franck--Condon geometry to 8~fs. Potential-energy contours are spaced by 0.25~eV relative to the Franck--Condon energy. Dashed contours lie below this energy and the dark contour marks zero.
\textbf{c}, Electronic purity calculated for the two stretching modes, with Auger decay excluded.
\textbf{d}, Molecular-frame tr-XPS calculated with nuclear motion, Auger decay, 0.7~fs pump and probe pulses, and one final ionic state with a core hole on each nitrogen. The dashed line marks a photoelectron kinetic energy of 395.02~eV.
\textbf{e,f}, Photoelectron yields with fixed and moving nuclei, respectively, compared with published theory~\cite{NNO_PRL2024}. Each trace is taken at the energy of strongest interference (395.02~eV here and 396~eV in the reference) and normalized to its own maximum. The delay axes are unshifted. The additional trace in \textbf{f} shows the effect of replacing the complex nuclear overlap $S(t)$ by $|S(t)|^2$ in the interference term.}
\label{fig:n2o-dynamics}
\end{figure}

The pump launches identical nuclear wavepackets on the two core-excited surfaces. The forces on the nuclei depend on which nitrogen carries the core vacancy, and the wavepackets separate.
By 8~fs, their mean N--O bond lengths differed by 0.13~\AA{} (Fig.~\ref{fig:n2o-dynamics}a,b, Supplementary Fig.~3 and Supplementary Movie~3). As the wavepacket overlap decreases, the electronic coherence decays. For two equally populated states with Auger decay excluded, the electronic purity falls from 1 for identical wavepackets to $1/2$ for zero overlap. The split-operator and Renormalizer calculations agreed in purity to within $8.1\times10^{-4}$ for the two stretching modes (Supplementary Table~2). At 3~fs, AUQChem retained more coherence than the published calculation, with purities of 0.668 and 0.623, respectively. By 7~fs, both predicted nearly complete loss of coherence, with purities of 0.508 and 0.504 (Fig.~\ref{fig:n2o-dynamics}c)~\cite{NNO_PRL2024}.

For tr-XPS, AUQChem calculated Dyson orbitals with OpenMolcas RASSI using state-averaged RASSCF wavefunctions in the ANO-L-VQZP basis and XMS-CASPT2 state mixing. The RASSCF calculations averaged over two core-excited neutral states and, separately, three cationic states. The agent wrote code to combine the Dyson orbitals with energy-normalized Coulomb waves and calculate the two interfering photoionization amplitudes leading to the same double-core-hole cation. Recognizing the difficulty of computing high-energy continuum states, the agent adopted a simplified description in which the photoelectron is approximated by a Coulomb wave influenced by the residual molecular ion. Comparison with the original calculations, presented in the following, demonstrates that this approximation performs remarkably well. With fixed nuclei, the first five beat maxima after pulse overlap agreed with published theory to within 6~fs (Fig.~\ref{fig:n2o-dynamics}e). With nuclear motion and Auger decay included, AUQChem predicted longer-lived beats (Fig.~\ref{fig:n2o-dynamics}d,f)~\cite{NNO_PRL2024}.

AUQChem recovered the 1.1~fs beat period and the loss of electronic coherence driven by nuclear stretching. It also identified a possible implementation error in the original paper that could explain why the late-time photoelectron beats decay faster in the published trace~\cite{NNO_PRL2024}. For geometry-independent probe dipoles, the photoelectron interference term is linear in the complex nuclear overlap $S(t)$, while the squared overlap $|S(t)|^2$ enters the electronic purity. The agent found that the erroneous use of $|S(t)|^2$ instead of $S(t)$ in the photoelectron interference term could account for the discrepancy. With the wavepackets, dipoles and Auger decay held fixed, replacing $S(t)$ by $|S(t)|^2$ reduced the root-mean-square difference between the normalized traces from 0.023 to 0.0064 over 2--7~fs and from 0.053 to 0.042 over the full 0--7~fs interval (Fig.~\ref{fig:n2o-dynamics}f). The closer agreement at late delays supports this explanation. Subsequent inspection of the original implementation confirmed that the squared overlap had indeed been used incorrectly, establishing the source of the discrepancy.

We further assess the accuracy of the core-excited potential-energy surfaces through comparison with independent spectroscopic data. The separation of the two nitrogen $K$-edge absorption resonances provides an experimental benchmark for the relative energies of the surfaces near the Franck--Condon geometry, where the pump launches the nuclear wavepackets. AUQChem predicted a splitting of 3.71~eV, compared with 3.63~eV in the published calculation and 3.60~eV in experiment~\cite{NNO_PRL2024,NNO_Yu2003}.
AUQChem also reproduced the broader absorption band at the central nitrogen site. Its calculated full width at half maximum of 0.92~eV lies within the measured range of 0.91--1.12~eV, while the terminal-site width of 0.67~eV lies just below the measured range of 0.68--0.83~eV (Supplementary Fig.~4a--c)~\cite{N2OPrince1999,N2OTanaka2006,N2OMa1991}. The proposed 4~eV pump bandwidth spans both resonances, allowing a single pulse to prepare their coherent superposition (Supplementary Fig.~4d)~\cite{NNO_PRL2024}.

\subsection{From photoionization amplitudes to core-resonant Raman signals}\label{sec:challenge-dipoles}
For a specified ionic channel, emission direction and phase convention, the one-photon delay is $\tau=\hbar\,\partial_E\arg D$, where $D$ is the complex photoionization amplitude and $E$ is the electron kinetic energy~\cite{Baykusheva2017A}. In stimulated X-ray Raman scattering, several core-excited states can connect the ground state to the same valence excitation. The relative signs of the products of absorption and emission dipoles determine how these pathways interfere~\cite{Biggs2012SXRS}.

\begin{figure}[!htbp]
\centering
\includegraphics[width=\linewidth]{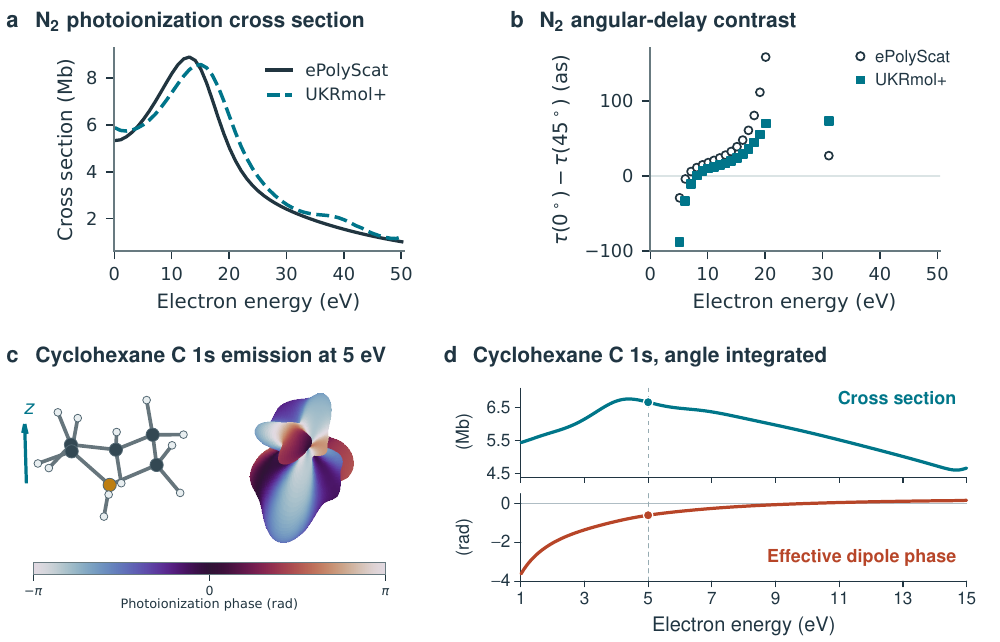}
\caption{Photoionization cross sections and phases in nitrogen and cyclohexane.
\textbf{a}, Orientation-averaged N$_2$ $3\sigma_g^{-1}$ cross section calculated with UKRmol+ and compared with ePolyScat~\cite{N2Data}.
\textbf{b}, Difference in emission delay between $0^\circ$ and $45^\circ$ to the N$_2$ axis for parallel polarization. Seventeen energies passed the intensity and phase checks (Supplementary Table~3).
\textbf{c}, Molecular-frame C~$1s$ emission from the marked carbon in twist-boat cyclohexane at 5~eV. Radius and colour encode the magnitude and phase of the velocity-gauge dipole. The $z$ axis denotes the light polarization.
\textbf{d}, Total C~$1s$ cross section and effective spectral phase for randomly oriented cyclohexane. Both use length-gauge amplitudes for six hole channels at equal electron kinetic energy, integrated over emission directions. The phase includes the Coulomb contribution and is referenced to 10~eV. Dots mark the energy closest to 5~eV.}
\label{fig:dipoles-workflows}
\end{figure}

Before applying the scattering calculation to carbon $1s$ photoionization of cyclohexane, we benchmarked it against Hockett's archived ePolyScat amplitudes for N$_2$ $3\sigma_g$ ionization~\cite{ePolyScat1994,N2Data}. AUQChem transferred restricted Hartree--Fock/cc-pVDZ orbitals from PySCF to UKRmol+ for a static-exchange $R$-matrix calculation with a sphere radius of $10a_0$ and partial waves through $\ell=6$~\cite{PySCF2020,UKRmol2020}. Across 51 electron energies, the root-mean-square differences from ePolyScat were 0.58~Mb for the cross section and 0.077 for the angular anisotropy parameter $\beta$ (Fig.~\ref{fig:dipoles-workflows}a and Supplementary Fig.~8a,b). To test the relative phase, we compared the delay for emission along the N$_2$ axis with that at $45^\circ$ to the axis. The root-mean-square difference between the two calculations was 35~as over the 17 energies that passed the intensity and phase criteria in both codes (Fig.~\ref{fig:dipoles-workflows}b and Supplementary Table~3).

For twist-boat cyclohexane, AUQChem coupled six localized C~$1s$-hole channels in a static-exchange UKRmol+ calculation with the cc-pVDZ basis, an $R$-matrix radius of $13a_0$ and partial waves through $\ell=6$. For emission from the carbon marked in Fig.~\ref{fig:dipoles-workflows}c at 5~eV, the intensity along $+z$ was 23\% of that along $-z$. The corresponding velocity-gauge phase difference was $\arg[D(+z)D^*(-z)]=-1.83$~rad (Supplementary Fig.~8d--g).

For randomly oriented cyclohexane, AUQChem summed the six channel intensities at equal electron kinetic energy and integrated over emission directions. The length-gauge cross section peaked at 6.75~Mb near 4.39~eV (Fig.~\ref{fig:dipoles-workflows}d). To obtain an effective spectral phase, the agent formed the complex dipole correlation between adjacent energies for each channel, averaged over molecular orientations, integrated over emission directions and summed over channels. Summing the resulting phase increments from the grid point nearest 10~eV yielded the effective phase $\phi_{\rm eff}$. Near 5~eV, the cross section was 6.66~Mb and the effective phase was $-0.605$~rad. Subtracting the outgoing $\ell=1$ Coulomb phase $\sigma_1$ gave an effective delay of $\hbar,\partial_E(\phi_{\rm eff}-\sigma_1)=74$~as (Supplementary Figs.~7 and~9).

For the nonlinear spectroscopy calculation, we turned to neutral \textit{p}-aminophenol. Attosecond X-ray absorption measurements have tracked electronic dynamics in this molecule after ionization~\cite{Driver2026PAP}. We asked whether tuning the pulses to the nitrogen or oxygen $K$ edge would favour different valence excitations in the neutral molecule.

\begin{figure}[!htbp]
\centering
\includegraphics[width=\linewidth,height=.735\textheight,keepaspectratio]{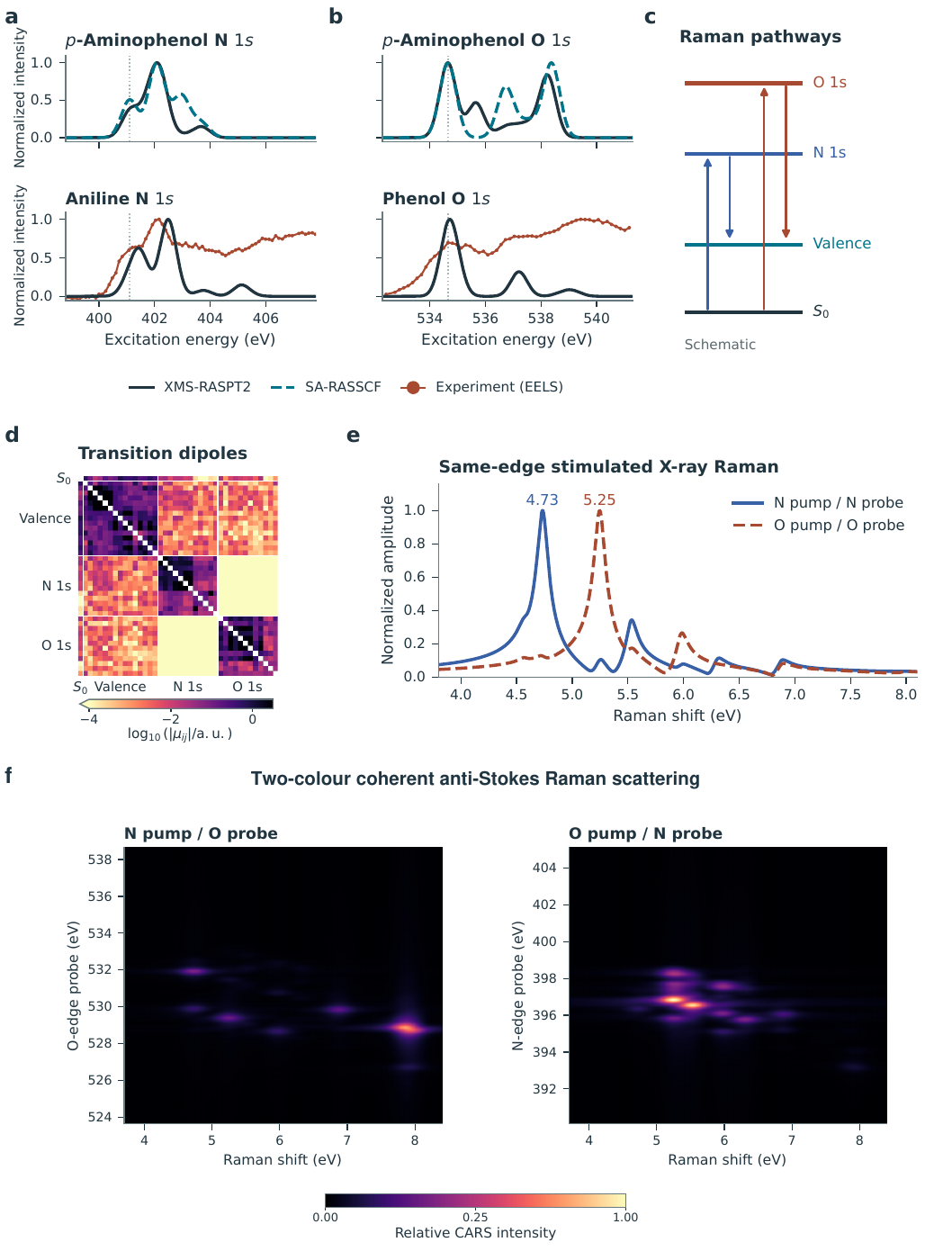}
\caption{Core excitation and X-ray Raman scattering in neutral \textit{p}-aminophenol.
\textbf{a,b}, Calculated N and O $K$-edge spectra (top) and comparison with electron energy-loss measurements of aniline and phenol (bottom)~\cite{Turci1996Aniline,Francis1992Phenol}. The first bright N and O transitions were aligned to 401.10 and 534.65~eV, respectively. Each trace is normalized to its maximum.
\textbf{c}, Raman pathways through N and O core excitations.
\textbf{d}, Transition dipole magnitudes for the 40-state RASSI manifold. The response calculation retains the signs of the Cartesian components.
\textbf{e}, Same-edge stimulated Raman spectra for 500~as pulses centred at 399.0 or 532.5~eV, normalized separately.
\textbf{f}, Two-colour coherent anti-Stokes Raman scattering for the two pump and probe assignments. The maps show $|\chi^{(3)}|^2$ as a function of pump--Stokes energy difference and probe energy. Both maps share a square-root colour scale.}
\label{fig:dipoles-cars}
\end{figure}

We used aniline and phenol as reference compounds for the amino and hydroxyl groups, respectively. OpenMolcas XMS-RASPT2~\cite{OpenMolcas2019} placed their first $\pi\pi^*$ excitations at 4.48 and 4.70~eV, compared with gas-phase absorption maxima of 4.48 and 4.61~eV~\cite{Kimura1964Aniline,Limao2016Phenol}. Aligning the first bright core transitions to the experimental reference energies required downward shifts of 4.23~eV for aniline and 4.46~eV for phenol. After alignment, the calculated spectra reproduced the first bands more closely than the higher-energy features (Fig.~\ref{fig:dipoles-cars}a,b)~\cite{Turci1996Aniline,Francis1992Phenol}.

For \textit{p}-aminophenol, the XMS-RASPT2 vertical energy of the lowest $L_b$ excitation was 4.19~eV (Supplementary Fig.~10a). For the Raman response, AUQChem used a separate fixed-geometry RASSCF/RASSI model comprising the ground state, 15 valence excitations and 12 core excitations at each edge. The agent retained the signs of the Cartesian dipoles when summing over intermediate states (Fig.~\ref{fig:dipoles-cars}c,d)~\cite{Biggs2012SXRS}. With both 500~as pulses centred at 399.0~eV near the nitrogen edge, the strongest predicted Raman feature occurred at 4.73~eV. With both pulses centred at 532.5~eV near the oxygen edge, a different feature dominated at 5.25~eV (Fig.~\ref{fig:dipoles-cars}e).

Using the same states and dipoles, AUQChem calculated the third-order susceptibility for two-colour coherent anti-Stokes Raman scattering (CARS). The pump was fixed at the first aligned core resonance of one element, the Stokes frequency was varied to scan the Raman shift and the probe was scanned across the other edge (Fig.~\ref{fig:dipoles-cars}f). With a nitrogen-edge pump and an oxygen-edge probe, the strongest feature occurred at a Raman shift of 7.85~eV. Reversing the edges favoured the 5.25~eV feature.

The scattering and Raman calculations used approximately 28,500 allocated CPU core-hours on S3DF (Table~\ref{tab:challenge-resources}). Testing the predicted directional asymmetry in cyclohexane would require resolving emission from a selected carbon site in the molecular frame. An angle-integrated experiment could test the energy dependence of the total cross section. In neutral \textit{p}-aminophenol, the calculations predict which Raman shifts to monitor for each choice of excitation and detection edges.
\clearpage
\subsection{Ultrafast charge transfer in aqueous ferricyanide}\label{sec:ferricyanide}
In ferricyanide, $[\mathrm{Fe(CN)}_6]^{3-}$, excitation near 400~nm promotes an electron from the cyanide ligands to the low-spin Fe(III) centre, preparing the bright $^2T_{1u}$ ligand-to-metal charge-transfer (LMCT) state with a nominal Fe(II) $d^6$ configuration and a hole on the ligands. Zhang et al.\ interpreted picosecond infrared signals in acetonitrile and dimethyl sulfoxide as evidence of ligand-hole localization~\cite{Zhang2012Ferricyanide}. In water, femtosecond Fe $L_3$-edge RIXS revealed how the ligand hole changes Fe--CN covalency~\cite{Jay2018Ferricyanide}. Ojeda et al.\ measured back electron transfer in water on a characteristic timescale of 0.5~ps and attributed the longer-lived infrared features to a vibrationally excited ground state~\cite{Ojeda2017Ferricyanide}. These measurements do not resolve the redistribution of population among individual LMCT states during the first tens of femtoseconds after excitation.

We asked AUQChem to benchmark its equilibrium model against published optical and X-ray spectra and to select the pump energy for the 50~fs dynamics. The agent first performed a fully quantum-mechanical (QM) calculation on each of two isolated clusters containing ferricyanide and twelve water molecules. For the liquid, the agent used OpenMM to sample the solvent around a rigid ferricyanide ion at 300~K. The periodic box contained 2,063 TIP3P water molecules and three K$^+$ counterions with Joung--Cheatham parameters~\cite{OpenMM82024,JorgensenTIP3P1983,JoungCheatham2008}. For the liquid-phase detachment, optical and X-ray calculations, only ferricyanide was treated quantum mechanically. The molecular mechanics (MM) environment supplied fixed point charges from waters and counterions within 20~\AA{} of Fe.

The CAM-B3LYP $\Delta$SCF detachment energies were 0.94 and 1.21~eV for the two clusters and $7.51\pm0.45$~eV across ten liquid configurations. Because the low-spin Fe(III) ground term is orbitally degenerate in the octahedral limit, we used these single-determinant estimates only to assess sensitivity to solvation (Supplementary Table~4). The unshifted TDA-B3LYP absorption spectrum averaged over 20 liquid configurations had maxima at 3.335 and 4.125~eV, compared with 2.98 and 4.09~eV in experiment~\cite{reinhard_ferricyanide_2023}. The calculation underestimated the band separation by 0.32~eV (Supplementary Fig.~11d).

\begin{figure}[!htbp]
\centering
\includegraphics[width=\linewidth]{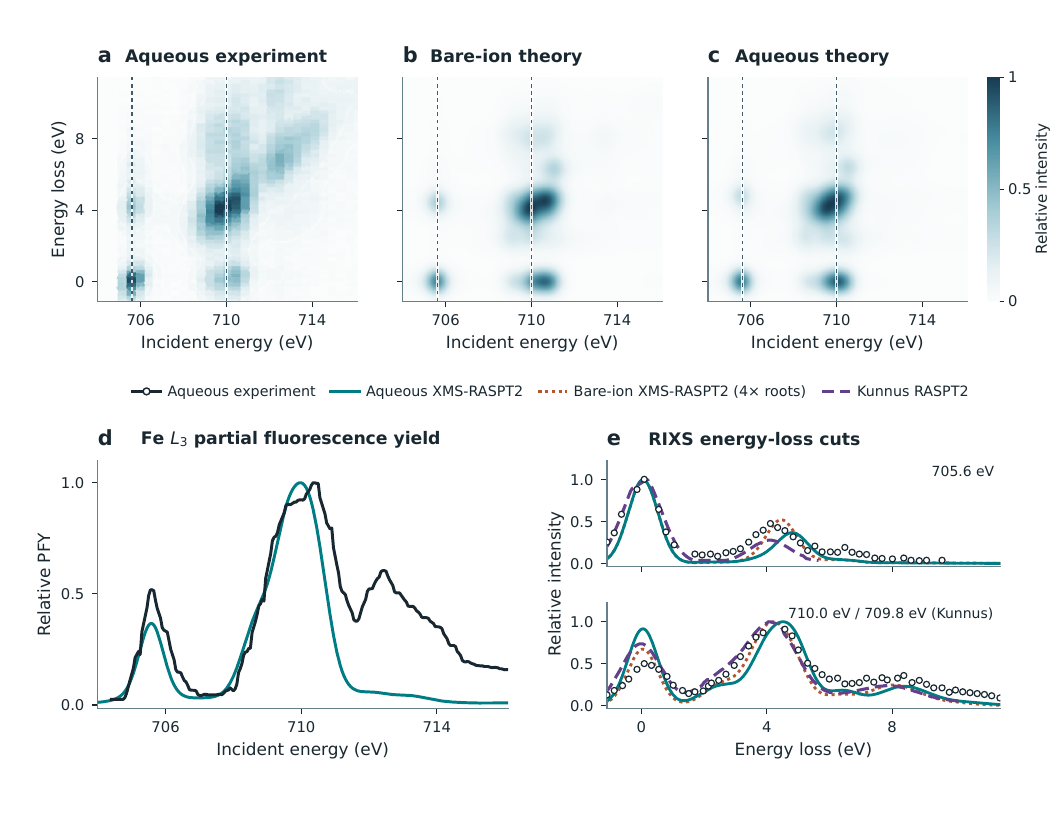}
\caption{Experimental and calculated Fe $L_3$-edge resonant inelastic X-ray scattering of ferricyanide.
\textbf{a}, Experimental RIXS map of aqueous ferricyanide digitized from Kunnus et al.~\cite{Kunnus2016Fe}.
\textbf{b}, Calculated bare-ion XMS-RASPT2 spectrum with an expanded manifold of core-excited states.
\textbf{c}, Calculated aqueous spectrum averaged over three solvent configurations. All maps are individually normalized to their maximum and displayed on a common linear colour scale. Vertical dashed lines indicate the incident photon energies selected in \textbf{e}.
\textbf{d}, Experimental and calculated partial fluorescence yields obtained by integrating the RIXS intensity over energy loss. The calculated incident-energy axis is aligned to the first experimental resonance at 705.6~eV.
\textbf{e}, Energy-loss spectra at the first and second resonances. The experimental data and previously published RASPT2 calculations of Kunnus et al.~\cite{Kunnus2016Fe} are compared with the bare-ion and aqueous XMS-RASPT2 calculations performed by AUQChem. The second resonance is evaluated at 710.0~eV in our calculations and 709.8~eV in the published calculation.}
\label{fig:ferri-xray}
\end{figure}

For Fe $L_3$-edge resonant inelastic X-ray scattering (RIXS), the agent combined XMS-RASPT2 energies with spin--orbit states and transition dipoles from OpenMolcas RASSI in the Kramers--Heisenberg expression. The bare-ion benchmark included 2,496 core-excited and 352 valence spin--orbit states. The agent averaged the embedded RIXS maps over three solvent configurations (Fig.~\ref{fig:ferri-xray}a--c). The first partial fluorescence yield (PFY) maximum shifted by $-0.024\pm0.005$~eV relative to an otherwise identical calculation without point charges (Supplementary Table~4).

After calibration to the first experimental resonance at 705.6~eV, the aqueous model placed the second PFY maximum at 709.95~eV, compared with 710.35~eV in experiment (Fig.~\ref{fig:ferri-xray}d). At the first resonance, the bare-ion calculation gave an inelastic-to-elastic peak-height ratio of 0.52, compared with 0.47 measured and 0.28 calculated by Kunnus et al.~\cite{Kunnus2016Fe}. At the second resonance, the aqueous model reproduced the position of the higher-energy-loss band (8.40~eV versus 8.4--8.5~eV) but underestimated its intensity (Fig.~\ref{fig:ferri-xray}e).

At the third resonance (712.4~eV), both models predicted only about 5\% of the maximum PFY, compared with 60\% in experiment. Norell et al.~\cite{Norell2018Ferricyanide} found that this resonance was sensitive to the number of core-excited states. Our two largest bare-ion calculations still yielded RIXS maps that differed by more than 5\%.

The agent constructed a single linear vibronic coupling (LVC) Hamiltonian for ferricyanide from bare-ion electronic-structure calculations at the reference geometry and at geometries displaced along the normal modes. Both ensembles used this parametrization. SHARC performed trajectory surface hopping on the resulting spin-free adiabatic potential-energy surfaces, including spin--orbit coupling in the electronic propagation~\cite{MaiSHARC4_2026,SHARC41Release2026}.

Both ensembles used bare-ion XMS-RASPT2 energies at the Franck--Condon geometry, with orbitals optimized separately for each spin and spatial symmetry block. For the bright $^2T_{1u}$ states, the agent used the LMCT-relaxed orbitals of the optical benchmark (Supplementary Fig.~11e). Frozen-orbital restricted active space configuration interaction calculations supplied the interstate vibronic couplings.

For the bare ion, the LVC model gave absorption maxima at 3.17 and approximately 4.6~eV after averaging over 300 geometries drawn from a 300~K Wigner distribution. A 400~nm pump (3.10~eV) lies 0.12~eV above the first measured maximum. To preserve this detuning, the agent centred the 5~fs pump at 3.29~eV.

In the aqueous SHARC trajectories, the LVC/MM model~\cite{PoloniusLVCMM_2023} treated only ferricyanide quantum mechanically. The mobile MM region comprised the 59--76 flexible TIP3P water molecules whose oxygen atoms initially lay within 8~\AA{} of Fe. The remaining waters and K$^+$ ions out to 20~\AA{} contributed fixed point charges. OpenMM supplied water--water forces and solute--water Lennard--Jones interactions. Multipoles fitted to the solute state and transition densities coupled the electronic states to the solvent field and determined the electrostatic forces exerted by the solute on the mobile waters (Supplementary Fig.~12 and Supplementary Table~4).

\begin{figure}[!htbp]
\centering
\includegraphics[width=\linewidth]{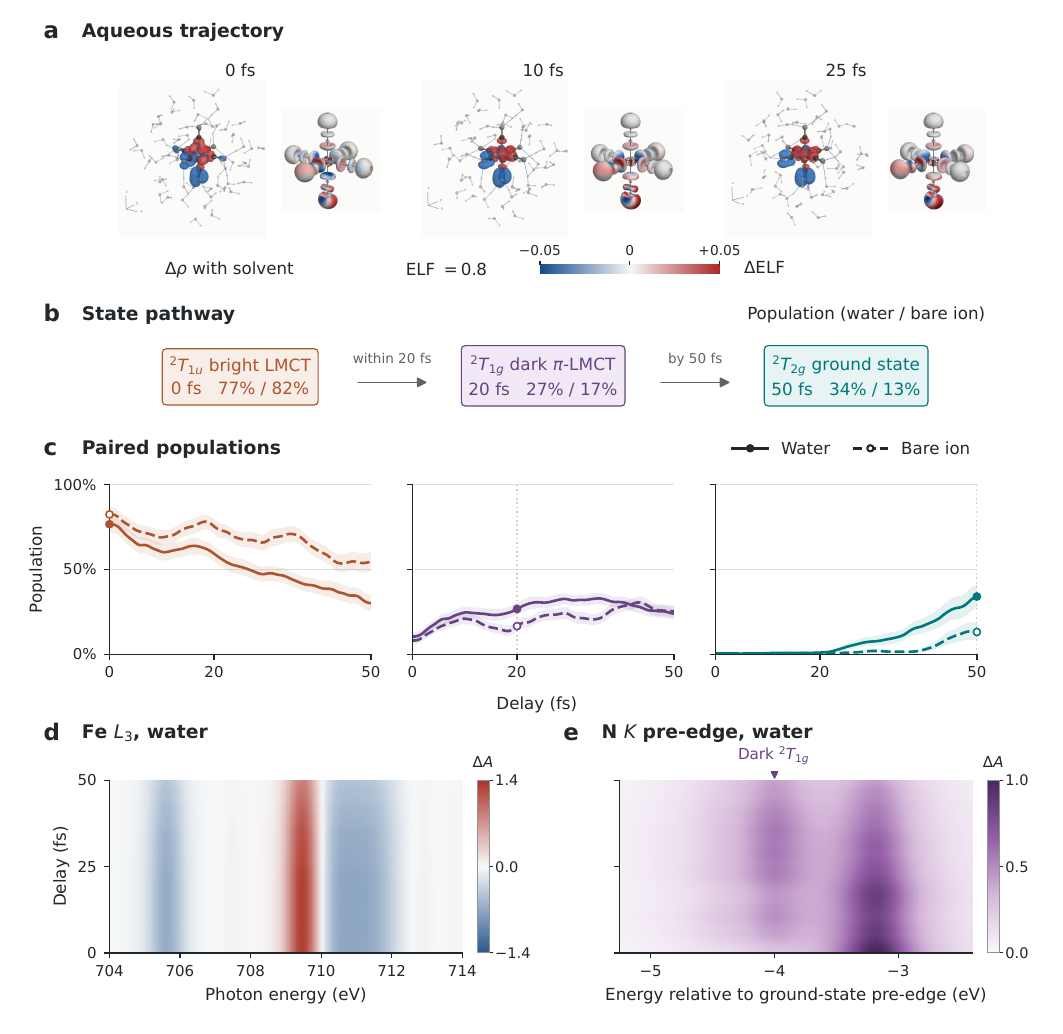}
\caption{Solvent effects on early charge transfer and predicted transient absorption in ferricyanide.
\textbf{a}, Electronic redistribution at 0, 10 and 25~fs in a separate aqueous pilot trajectory (Supplementary Movie~4). The density-difference surfaces ($\pm0.004~e\,a_0^{-3}$) and electron localization function (ELF) surface at 0.8 use frozen-orbital solute densities at the Franck--Condon geometry~\cite{BeckeEdgecombe1990,Burnus2005}. Density differences and ELF colour changes are relative to the lowest state of ground-state $^2T_{2g}$ character. Water positions are taken from the moving TIP3P trajectory.
\textbf{b}, Dominant transfer pathway and mean diabatic populations in water and in the bare-ion reference at 0, 20 and 50~fs.
\textbf{c}, Mean diabatic populations of the three electronic manifolds across 94 matched trajectory pairs.
\textbf{d,e}, Predicted aqueous difference absorption at the Fe $L_3$ and N $K$ edges. Both calculations weight bare-ion probe spectra by the aqueous populations. The Fe signal is scaled to the ground-state absorption maximum and the N signal to the largest calculated aqueous transient over the energy and time window. Nitrogen-edge energies are relative to the ground-state pre-edge.}
\label{fig:ferri-dynamics}
\end{figure}

Each pair shared the initial solute coordinates, velocities, electronic state index and random seed. Of the 100 pairs launched, 94 passed the electronic propagation checks and entered the 50~fs comparison (Fig.~\ref{fig:ferri-dynamics}b,c).

In both ensembles, population flowed from the bright $^2T_{1u}$ LMCT state into the optically dark $^2T_{1g}$ state, through which most back electron transfer proceeded (Fig.~\ref{fig:ferri-dynamics}b,c). Solvent-induced mixing gave the two ensembles slightly different initial diabatic populations. At 20~fs, the mean dark-state population was 0.27 in water and 0.17 in the bare ion (paired difference 0.10, 95\% bootstrap interval 0.06--0.14). The integrated bright-to-dark transfer over 50~fs was similar in the two ensembles (0.33 and 0.35, respectively). By 50~fs, the population of the $^2T_{2g}$ ground-state manifold reached 0.34 in water and 0.13 in the bare ion (paired difference 0.21, 95\% bootstrap interval 0.12--0.30). At the Jahn--Teller-distorted $D_{4h}$ reference geometry, the spin-free $^2T_{2g}$ term splits into $^2E_g$ and $^2B_{2g}$ components. At 50~fs, about 16\% of the aqueous $^2T_{2g}$ population projected onto the higher $^2B_{2g}$ component, which lies 0.037~eV above $^2E_g$ at this geometry. Population transfer into the $^2T_{2g}$ manifold may therefore involve electronic components that were energetically higher at the initial distorted geometry. Including the twelve nearest waters in the QM region would test the sensitivity of these populations to solvent polarization.

The agent calculated state-specific absorption spectra at the bare-ion Franck--Condon geometry. The transition energies and strengths were fixed. Only the diabatic populations used to weight the spectra varied with delay and between ensembles. The Fe $L_3$-edge spectator model assigns identical spectra to both LMCT states because they share the same nominal Fe $d^6$ configuration. The signal near 709.45~eV weakens as the ground-state manifold repopulates (Fig.~\ref{fig:ferri-dynamics}d).

At the nitrogen $K$ edge, the agent used fixed N $1s$ orbitals and state-specific hole densities to calculate transition strengths. The one-electron model assumes that excitation from the ground state or either LMCT state reaches the same core-hole configuration at a given nitrogen site. Each LMCT transition therefore lies below the ground-state pre-edge by the corresponding vertical excitation energy, approximately 3.2~eV for the bright state and 4.0~eV for the dark state (Fig.~\ref{fig:ferri-dynamics}e).

Previous nitrogen-edge measurements resolved ligand contributions to the equilibrium RIXS spectrum of aqueous ferricyanide~\cite{Kunnus2016Fe} and detected ferricyanide formation after photo-oxidation of ferrocyanide~\cite{Jay2020Ferrocyanide}. AUQChem proposed exciting aqueous ferricyanide directly near 400~nm and measuring nitrogen $K$-edge absorption with a pump--probe response below 10~fs. The agentic framework predicted that population transfer to the dark state will increase absorption on the low-energy side of the pre-edge within the first 20~fs.

\section{Discussion}\label{sec:conclusion}
Starting from a human researcher's educated prompt in each challenge, AUQChem built and tested open-source quantum chemistry workflows that reproduced measured signals and predicted what new ultrafast experiments could reveal. For cyclobutanone, it recovered both observed fragmentation channels and captured the early diffraction rise with accuracy comparable to the leading calculations in the community challenge~\cite{CBUWang2025,CBUGreen2025}. For core-hole coherence, it combined open-source software with a wavepacket propagator it wrote to reproduce the coherence decay and photoelectron beat period of a published MCTDH study without access to the original implementation. Benchmarks against independent photoionization calculations and measured absorption spectra established workflows for predicting carbon $1s$ photoemission delays in cyclohexane and nonlinear X-ray Raman signals in \textit{p}-aminophenol. For aqueous ferricyanide, AUQChem benchmarked its model against published optical and X-ray spectra, then predicted that nitrogen $K$-edge absorption could reveal the buildup of a dark charge-transfer state within 20~fs of excitation.

The four challenges accounted for 67.2 estimated researcher session-hours, 99.1~h of recorded agent activity and 115,431.5 allocated CPU core-hours, with an estimated model cost of US\$2,589. Shared cluster operations and skill development accounted for a further 14.0 researcher session-hours (Table~\ref{tab:challenge-resources}). These figures include workflow development and validation. Researchers using the AUQChem skill tree can build on tested interfaces, benchmarks and restart procedures. Quantifying the time saved through reuse will require a matched comparison.
To achieve similar performances, group of researchers could give a compatible agent the AUQChem skill tree and have it submit jobs remotely to the group's laboratory cluster or an on-demand computing service, as supported by tools such as Claude Science~\cite{ClaudeScience2026}. The skill tree would guide the agent through setting up the required software and reproducing a reference calculation. Once the researchers had checked the result, they could use the same workflow to predict how changing the molecule, pump wavelength or probe energy would affect the signal in their own experiment, for example.

\textbf{We envision an open-source, agent-driven research infrastructure for ultrafast molecular science in which the practical knowledge developed in one laboratory becomes available to researchers and their agents in another.} Theoretical groups could publish new methods together with executable workflows, reproducible benchmarks and a description of the physical regimes in which their predictions are reliable. Experimental groups could adapt these workflows to their own scientific questions, compare predictions with measurements and contribute their findings back to the community. Such an infrastructure could allow theoretical advances to reach experimental laboratories more rapidly, while giving theorists access to a growing body of experimental tests that reveal where further methodological developments are needed.

A more ambitious prospect is to use agentic quantum chemistry frameworks to propose new experiments. Given competing descriptions of a molecular process, an agent could explore which combination of molecules, excitation conditions and detection schemes would produce the most distinguishable experimental signatures. For attosecond quantum control, an agent could combine simulations of molecular dynamics with the design of phase-stable pulse trains at X-ray free-electron lasers~\cite{Robles2025} to identify protocols that steer electronic dynamics reliably despite shot-to-shot fluctuations.

Perhaps the most consequential contribution of agentic quantum chemistry will be its ability to help researchers conceive experiments that challenge the very theories used to design them.

\clearpage
\section{Methods}

\subsection{Agent configuration and workflow design}
We ran Claude Code on the SLAC Shared Science Data Facility (S3DF)~\cite{SLACClaudeCode,S3DF}, primarily with Claude Opus~5.5 (\texttt{us.anthropic.claude-opus-5-5}). We set the reasoning effort to \texttt{medium}, \texttt{high} or, most often, \texttt{xhigh} (extra high).

Within the scientific and computational constraints set by the researcher, the agent chose which open-source programs to combine and in what order to run them. It used intermediate checks to decide whether to proceed, repeat a calculation or revise the workflow.

Across the four challenges, the agent used OpenMolcas and PySCF for electronic structure~\cite{OpenMolcas2019,OpenMolcas2023,PySCF2020}, SHARC for surface hopping~\cite{MaiSHARC4_2026,SHARC41Release2026} and OpenMM for molecular mechanics~\cite{OpenMM82024}. It used Renormalizer for tensor-network wavepacket propagation~\cite{ren2018time,li2020numerical} and UKRmol+ (UKRmol-in, UKRmol-out and GBTOlib) for continuum photoionization~\cite{UKRmol2020}. Supporting tools included geomeTRIC for geometry optimization~\cite{WangGeomeTRIC2016}, \texttt{xtb} for screening hydrated structures with GFN2-xTB~\cite{GFN2xTB2019} and ParmEd for preparing molecular mechanics topologies~\cite{ParmEd2026}.

Table~\ref{tab:auq-methods} summarizes the electronic-structure methods, dynamics or response calculations and software used to predict each observable for the six molecular systems.

\subsection{The AUQChem skill tree}
We developed AUQChem by pairing Markdown instructions with reusable Python routines. In the public release (v1.5.3)~\cite{AUQChem2026}, the entry file \texttt{skills/auqchem/SKILL.md} guides the agent in selecting from eleven specialist skills. The instructions specify which quantities to extract from one program, how to pass them to the next and how to verify the transfer. Supplementary Fig.~1 shows the structure of the skill tree, and the Supplementary Information describes its implementation and tests.

The agent used built-in interfaces where available and incorporated tested corrections into AUQChem. For cyclobutanone, it wrote a Python wrapper that enabled the OpenMolcas interface in SHARC~4.1 to read wavefunction overlaps in the format produced by OpenMolcas~26.06. The repository documents software issues in \texttt{reported-bugs/} and provides version-specific fixes and installation instructions in \texttt{patches/}.

The agent can combine routines from different skills to predict a single observable. For time-resolved X-ray photoelectron spectroscopy, \texttt{dyson\_coulomb\_dipoles.py} calculates photoionization amplitudes from Dyson orbitals and energy-normalized Coulomb waves. The script \texttt{trxps\_signal.py} combines these amplitudes with the time-dependent overlap of nuclear wavepackets to calculate interference between pathways leading to the same ionic state.

For transient X-ray absorption, \texttt{xas\_bridge.py} matches electronic states between dynamics and core-excitation calculations, and \texttt{assemble\_xas.py} separates population and coherence contributions to the spectrum. Other routines calculate electron diffraction from trajectories and tabulated scattering amplitudes (\texttt{ued\_iam.py})~\cite{ELSEPA2005} and evaluate the electron density and electron localization function on a real-space grid (\texttt{wavefunction\_grid.py})~\cite{BeckeEdgecombe1990,Burnus2005}. For the worked examples, \texttt{compare\_results.py} checks numerical values and curves against reference results using predefined tolerances.

We tested two extensions separately from the four challenges. The current release combines OpenMolcas with AugerOca to calculate normal Auger electron spectra following $K$-shell ionization~\cite{TenorioAugerOca2022}. It also includes an AI-generated implementation of the multiconfiguration time-dependent Hartree (MCTDH) method for propagating nuclear wavepackets on coupled electronic states~\cite{MeyerMCTDH1990,AUQChem2026}, benchmarked on pyridine.

\subsection{Computational accounting}
We estimated model costs by applying model-specific list prices to recorded token counts, including those of subagents. The Supplementary Information gives the accounting procedure under \emph{Software and computational resources}. During manuscript preparation, we used a local OpenAI Codex (Astra 6) interconnected via ssh to the S3DF cluster to critically check reported values against archived outputs and to verify figures and references.

\begin{table}[!htbp]
\centering
\caption{Electronic structure, dynamics and signal calculations for the six molecular systems. The first column identifies the corresponding tables in the Supplementary Information (SI). Widths are full widths at half maximum.}
\label{tab:auq-methods}
\small
\setlength{\tabcolsep}{0pt}
\renewcommand{\arraystretch}{1.12}
\begin{tabular}{@{}>{\raggedright\arraybackslash}p{.186\linewidth}@{\hspace{.021\linewidth}}>{\raggedright\arraybackslash}p{.259\linewidth}@{\hspace{.021\linewidth}}>{\raggedright\arraybackslash}p{.256\linewidth}@{\hspace{.021\linewidth}}>{\raggedright\arraybackslash}p{.236\linewidth}@{}}
\toprule
\textbf{System} & \textbf{Electronic structure} & \textbf{Dynamics or response} & \textbf{Observable and checks} \\
\midrule
\textbf{1}\par Cyclobutanone\par\smallskip SI Table~1 &
XMS-CASPT2 with 8 electrons in 8 orbitals for three singlets (OpenMolcas). Unrestricted B3LYP/def2-TZVP for $S_0$ dynamics (PySCF). &
Surface hopping from $S_2$ in 30 trajectories (SHARC). Of these, 26 continued on $S_0$ with a velocity Verlet integrator. Both stages used 0.5~fs steps. &
Electron diffraction from both stages using ELSEPA amplitudes. Gaussian response widths of 190~fs (SLAC) and 130~fs (Shanghai). \\
\addlinespace[2pt]\midrule
\textbf{2}\par N$_2$O\par\smallskip SI Table~2 &
RASSCF with XMS-CASPT2 state mixing (OpenMolcas). The neutral and cation had 16 and 15 active electrons, respectively, in 12 orbitals. &
Split-operator propagation of two coupled stretches and a separate bend. Renormalizer provided an independent check for the stretches. &
Photoelectron beats from RASSI Dyson orbitals, Coulomb waves and nuclear overlap. Pump and probe widths of 0.7~fs each. \\
\addlinespace[2pt]\midrule
\textbf{3a}\par N$_2$\par\smallskip SI Tables~3, 5 and~6 &
Restricted Hartree--Fock with the cc-pVDZ basis (PySCF). Ionization from $3\sigma_g$. &
Static-exchange scattering (UKRmol+), $R=10a_0$ and $\ell\leq6$. &
Cross sections at 51 energies and angular delay contrasts at 17 energies compared with ePolyScat. \\
\addlinespace[2pt]\midrule
\textbf{3a}\par Cyclohexane\par\smallskip SI Tables~3 and~6 &
Restricted Hartree--Fock with the cc-pVDZ basis (PySCF). Six localized C~$1s$ holes. &
Six coupled channels in static exchange (UKRmol+), $R=13a_0$ and $\ell\leq6$. &
Site-resolved emission in the velocity gauge. Cross sections and delays for random orientations in the length gauge. \\
\addlinespace[2pt]\midrule
\textbf{3b}\par \textit{p}-Aminophenol\par\smallskip SI Table~3 &
RASSCF with 14 electrons in 22 orbitals. RASSI supplied signed transition dipoles (OpenMolcas). &
Fixed-geometry sum over 15 valence excitations and 12 core excitations at each edge. &
Stimulated X-ray Raman spectra with 500~as pulses. Two-colour anti-Stokes maps with 0.20~eV Gaussian broadening. \\
\addlinespace[2pt]\midrule
\textbf{4}\par Ferricyanide\par\smallskip SI Table~4 &
XMS-RASPT2 energies and RASCI vibronic couplings from a valence space of 27 electrons in 19 orbitals (OpenMolcas). &
Surface hopping in the gas phase (LVC) and in water (LVC/MM) using SHARC, with OpenMM for the solvent. A 5~fs pump at 3.29~eV and 0.25~fs steps over 50~fs. &
Fe~$L_3$ and N~$K$ transient absorption from 94 of 100 matched pairs. The N~$K$ pre-edge used a 0.60~eV Lorentzian width. \\
\bottomrule
\end{tabular}
\end{table}
\clearpage

\clearpage

\section*{Data availability}
The numerical outputs underlying the four challenges are archived in the respective S3DF project directories. The accompanying \texttt{source\_data/} folder includes the cyclobutanone bond-distance series and diffraction fits, the N$_2$O overlap and bandwidth checks, the N$_2$ scattering comparison, the cyclohexane cross section and photoemission delay, ferricyanide snapshot and paired-trajectory diagnostics, and the project-level resource accounting. The SLAC cyclobutanone measurements and plotting code are available in the published data deposit~\cite{CBUSLACData2025}. The N$_2$ photoionization benchmark is distributed with ePSproc~\cite{N2Data}. The primary publications cited with the figures identify the experimental spectra used for comparison. Access to the remaining project outputs is managed through the SLAC project.

\section*{Code availability}
The AUQChem skill tree, analysis tools, and Slurm job scripts are available under the Apache~2.0 license at \url{https://github.com/fedefirefox/AUQChem}. The calculations reported here used successive development versions. Version~1.5.3~\cite{AUQChem2026} provides prompts, reference outputs and numerical checks for selected calculations from all four challenges.

\section*{Acknowledgements}
This work is supported by the US Department of Energy, Office of Science, Office of Basic Energy Sciences under contract no. DE-AC02-76SF00515. This work used the SLAC Shared Science Data Facility and access to Claude Code through the SLAC program development initiative.

\section*{Competing interests}
The authors declare no competing interests.

\clearpage

\end{document}


\vspace{5pt}
{\large\bfseries Agentic quantum chemistry for predicting ultrafast molecular observables\par}
{\large Supplementary Information\par}
Federico Vismarra, Antonio Pic\'on, Sebastian Mai, Marc Alias-Rodriguez, David Cesar, Leticia Gonz\'alez, Hans Jakob W\"orner and James P. Cryan\par
\vspace{7pt}
\section{The AUQChem skill tree}\label{sec:interfaces}
AUQChem organizes instructions and analysis programs by the quantity a researcher wants to calculate. A \emph{skill} describes a task, the data it requires, the procedure and the checks on the result. The entry point, \texttt{auqchem}, directs the agent to a primary skill for the current step and to supporting skills as needed. For example, calculating a photoelectron angular distribution requires both the orbitals of the target and amplitudes for the outgoing electron. The agent consults \texttt{pyscf} for the orbital calculation and \texttt{ukrmolplus} for the scattering problem.

\begin{figure}[H]
\centering
\includegraphics[width=\linewidth]{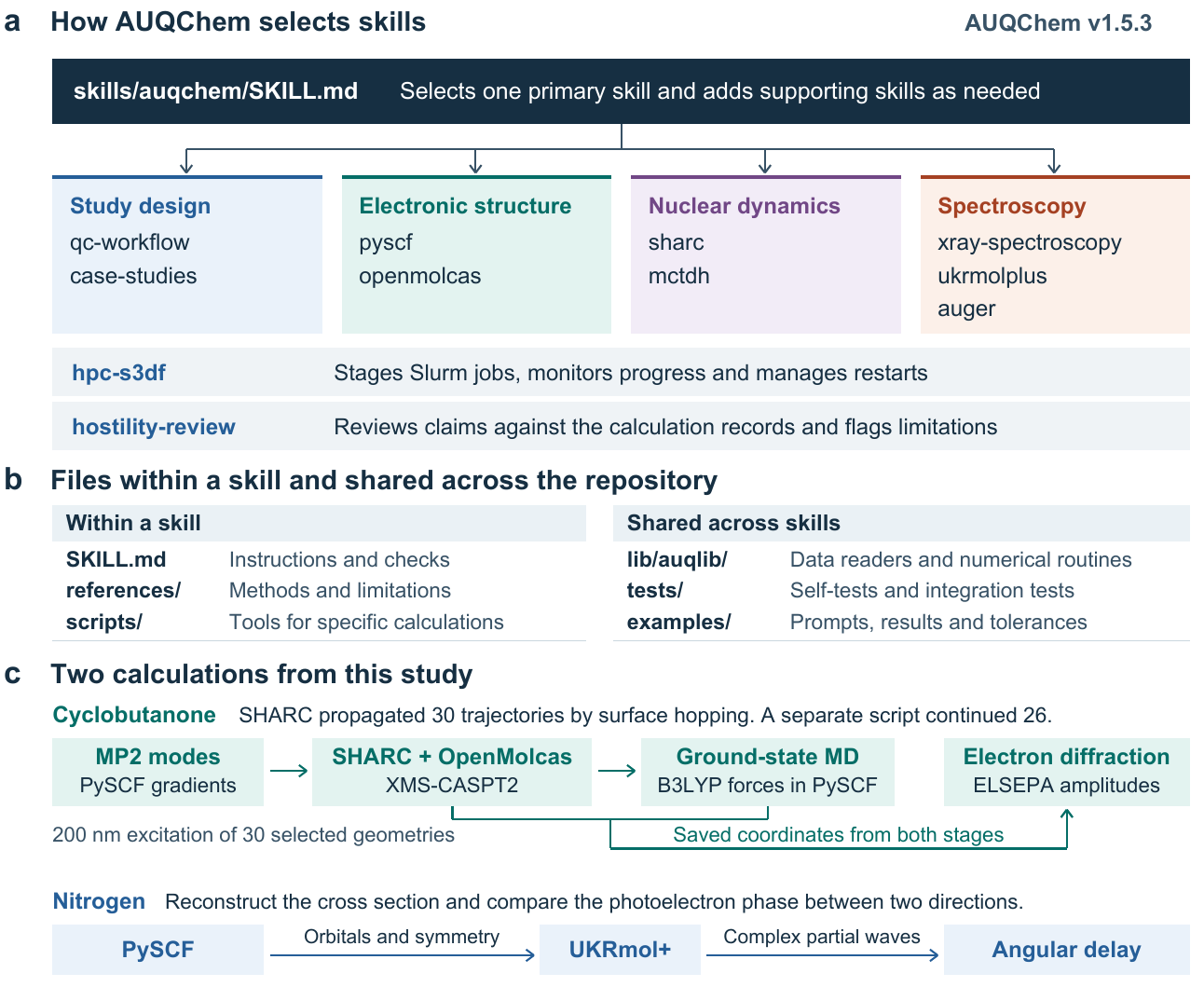}
\caption{\textbf{Organization of AUQChem.} \textbf{a}, The eleven specialist modules grouped by function. Job management and scientific review can be used at several stages. \textbf{b}, The entry file for a skill, its supporting material and the shared tools for analysis and testing. \textbf{c}, Two examples from the study. For cyclobutanone, SHARC obtains energies, gradients and wavefunction overlaps through its OpenMolcas interface. Coordinates from surface hopping and subsequent ground-state dynamics both enter the diffraction calculation. For nitrogen, the scattering calculation yields the amplitudes used to obtain angular delays.}
\label{fig:architecture}
\end{figure}

\clearpage
\noindent\includegraphics[width=\linewidth,height=.875\textheight,keepaspectratio]{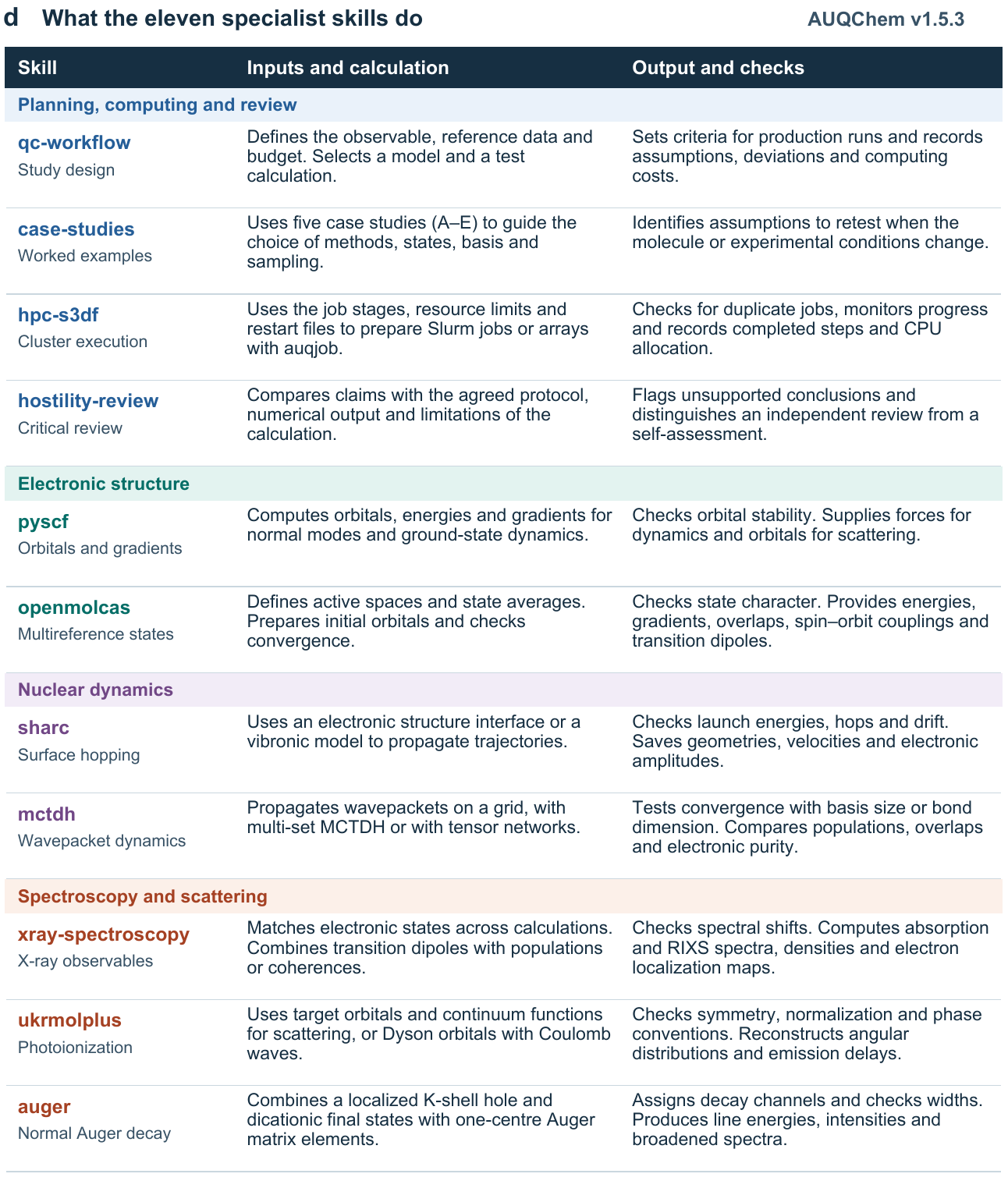}\par
{\small\textbf{Supplementary Fig.~\ref{fig:architecture} (continued).} \textbf{d}, Tasks, data products and checks described by each module. The modules guide the agent in using numerical solvers and analysis programs. The choice of modules depends on the observable.\par}
\clearpage

\subsection{From a scientific question to a calculation}
The researcher specifies the molecule, excitation, measurement and available computing time. The \texttt{qc-workflow} module guides the choice of electronic states, nuclear dynamics and probe model. It also identifies which calculations can be tested at a single geometry and which require an ensemble. For ferricyanide we compared vertical electron-detachment energies across solvation models to assess their sensitivity to electrostatic embedding.

The \texttt{case-studies} module links six worked examples covering transient absorption, core--valence dipoles, photoionization, core-hole coherence, electron diffraction and normal Auger decay. Each example records the order of calculations, assumptions and numerical difficulties. A new calculation can reuse the sequence while changing the active space, energy grid and convergence criteria to suit the molecule.

\subsection{Connecting programs and constructing observables}
Each skill has a short \texttt{SKILL.md} file that points to detailed procedures and, where available, executable scripts. Shared routines read OpenMolcas and SHARC outputs.

\textbf{Electron diffraction.} The OpenMolcas instructions cover active-space selection, initial orbitals and convergence checks. During propagation, SHARC called \texttt{SHARC\_MOLCAS.py} through a local wrapper. The wrapper adapted the RASSI output parser and handled retries when electronic-structure calculations failed. We compared the initial energies of all 30 trajectories with the single-point calculations used for pump selection. The largest difference was about $4\times10^{-8}\,E_{\rm h}$. The script \texttt{ued\_iam.py} calculated diffraction from the saved geometries.

\textbf{Transient absorption and electron localization.} Energy ordering can change between the valence calculation and a core-excitation calculation on the same geometry. The script \texttt{xas\_bridge.py} uses signed overlaps between configuration-interaction vectors to identify corresponding states. The script \texttt{assemble\_xas.py} combines the resulting transitions into spectra, energy--delay maps and time traces over selected spectral windows. A separate program, \texttt{wavefunction\_grid.py}, evaluates electron densities and localization functions on a spatial grid.

\textbf{Photoelectron spectra.} The scattering workflow transfers PySCF orbitals to UKRmol+ in Molden format. The \texttt{ukrphase} routines handle the complex partial waves. A different calculation is needed for the N$_2$O interference signal. Nuclear propagation supplies the complex overlap between the two wavepackets, while Dyson orbitals and continuum functions determine the ionization amplitudes. The \texttt{trxps\_signal.py} and \texttt{trxps\_detection.py} routines combine these quantities for a specified detection geometry.

\subsection{Testing numerical routines and interfaces}
We tested how the OpenMolcas launch scripts handle Slurm jobs using a stand-in executable. Numerical checks require separate calculations. In the photoionization workflow, reconstructing the cross section tests the normalization of exported amplitudes. The angular-delay comparison tests relative phases that an integrated cross section cannot resolve (Supplementary Table~\ref{tab:diagnostics}).

\clearpage

\section{Supplementary Methods}\label{sec:protocols}
Article Table~2 summarizes the calculations. Here we describe the assumptions, exclusions and tests that affect the interpretation of each signal.
\subsection{Cyclobutanone diffraction and access to reference data}\label{sec:cyclomethod}
We withheld the published time-resolved measurements and competing predictions from the agent until we had fixed the protocol and launched all 30 trajectories. The agent could consult static spectra and acquisition settings~\cite{CyclobutanoneChallenge2026}. Possible exposure to the published results during model training is unknown. 

After aligning the static absorption band to the gas-phase UV spectrum~\cite{UdvarhaziElSayed1965,KellerRudek2013Atlas}, we used oscillator strengths and a 0.10~eV FWHM Gaussian centred at 6.199~eV to select the initial conditions. A discontinuity along a pilot dissociation trajectory prompted a comparison of nine combinations of electronic-structure method and basis set. We selected broken-symmetry B3LYP/def2-TZVP by comparing the ring-opening curve with XMS-CASPT2 and the fragment energies with CCSD(T). The usual switch required at least 5~fs on $S_0$ and a gap to $S_1$ above 1~eV. The diffraction calculation used the interatomic distances at each saved geometry and tabulated elastic scattering amplitudes. We convolved the independent-atom signal with the Gaussian response of each instrument before fitting the rise (Supplementary Table~\ref{tab:cbu-methods}). In the SLAC $7\leq s<8$~\AA$^{-1}$ window, the calculated and measured diffraction rise midpoints were $143\pm22$ and $139\pm31$~fs \cite{CBUGreen2025,CBUSLACData2025}. Unweighted error-function fits used 30 experimental delays and the 29 delays covered by the convolved calculation. The quoted errors are nominal 68\% intervals from the fit covariance, conditional on the width bounds. The calculated width reached its 0.20~ps upper bound and the experimental width its 0.10~ps lower bound. Raising the upper bound to 0.40~ps moved the calculated midpoint to 166~fs. The reported uncertainty therefore does not include the full sensitivity to the assumed rise width. Article Fig.~3 and Supplementary Movies~1--2 follow one trajectory. Product fractions at 1.10~ps use the 26 trajectories that reached that time (15 CO + C$_3$H$_6$, 11 ketene + ethylene and no surviving open rings); they do not assume an outcome for the four trajectories that failed to reach the analysis time.

\subsection{Wavepacket coherence and photoelectron yield in nitrous oxide}\label{sec:n2o-method-detail}
\begin{figure}[H]
\centering
\includegraphics[width=\linewidth,height=.66\textheight,keepaspectratio]{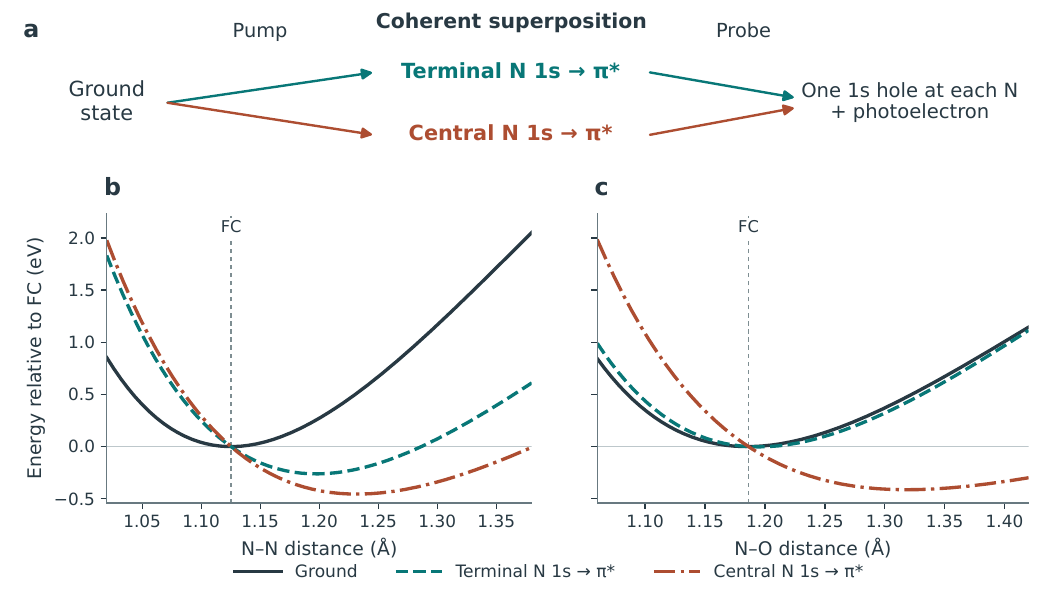}
\caption{Core excitation pathways and potential-energy cuts in N$_2$O. \textbf{a}, The arrows trace the two pathways from left to right. The pump prepares a coherent superposition of terminal- and central-nitrogen $1s\rightarrow\pi^*$ excitations. Ionization at the other nitrogen connects either component to the same two-site double-core-hole cation and a photoelectron~\cite{NNO_PRL2024}. \textbf{b,c}, Cuts through the ground-state and two core-excited surfaces along the N--N and N--O distances. The other bond is held at its Franck--Condon value ($r_\mathrm{NN}=1.1253$~\AA{}, $r_\mathrm{NO}=1.1862$~\AA{}). Energies are relative to each state's value at that geometry. Dashed lines mark the Franck--Condon bond lengths.}
\label{fig:n2o-excitation}
\end{figure}

\begin{figure}[H]
\centering
\includegraphics[width=\linewidth]{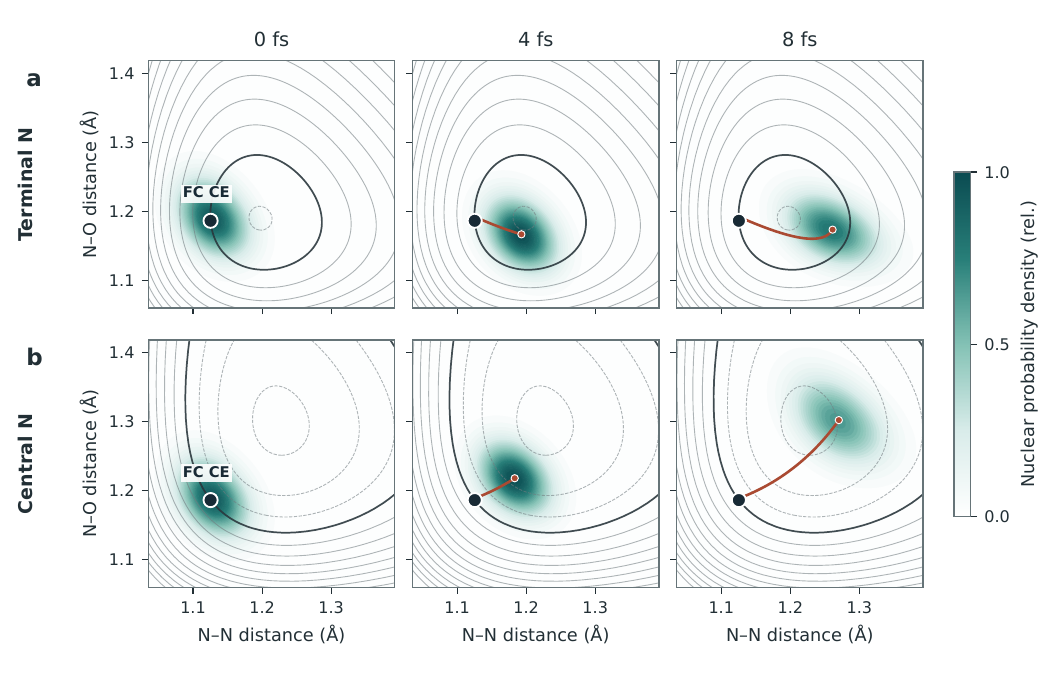}
\caption{Nuclear probability density after impulsive excitation of the terminal (\textbf{a}) or central (\textbf{b}) nitrogen. The snapshots share one density scale. Potential-energy contours are spaced by 0.25~eV relative to the Franck--Condon geometry. The dark contour marks zero and dashed contours mark negative energies. The navy point (FC CE) marks the Franck--Condon geometry of vertical core excitation ($r_{\mathrm{NN}}=1.1253$~\AA{}, $r_{\mathrm{NO}}=1.1862$~\AA{}). The rust paths and endpoints track the mean bond lengths.}
\label{fig:si-n2o-wavepackets}
\end{figure}

Supplementary Fig.~\ref{fig:n2o-excitation} shows the excitation pathways and cuts through the potential-energy surfaces. We used single-state RASSCF/CASPT2 for the ground state and two-state-averaged RASSCF followed by XMS-CASPT2 for the core-excited states. A split-operator calculation propagated the coupled N--N and N--O stretches. The bend was treated separately in one dimension. Supplementary Fig.~\ref{fig:si-n2o-wavepackets} and Movie~3 show the nuclear packets on the two core-excited surfaces. For equal electronic populations and unit-normalized stretch packets, the purity before Auger decay is $(1+|\langle\chi_t|\chi_c\rangle|^2)/2$. Independent split-operator and matrix-product-state propagation gave a maximum stretch-purity difference of $8.1\times10^{-4}$ (Supplementary Table~\ref{tab:n2o-methods}).

The aligned-molecule calculation selects emission parallel to the light polarization and perpendicular to the molecular axis. The pump and probe each have 0.7~fs duration. Both ionization pathways lead to the same cation with one core hole on each N atom. OpenMolcas RASSI supplied the Dyson orbitals connecting the neutral states to that cation. We used the same 12 active orbitals for the neutral and cation, with 16 and 15 active electrons, respectively. A custom Python code evaluated the continuum dipoles (Supplementary Table~\ref{tab:n2o-methods}). The delay traces use the kinetic energy of strongest interference, 395.02~eV in AUQChem and 396~eV in the published calculation. Each trace is normalized to its maximum \cite{NNO_PRL2024}.

\begin{figure}[H]
\centering
\includegraphics[width=\linewidth,height=.66\textheight,keepaspectratio]{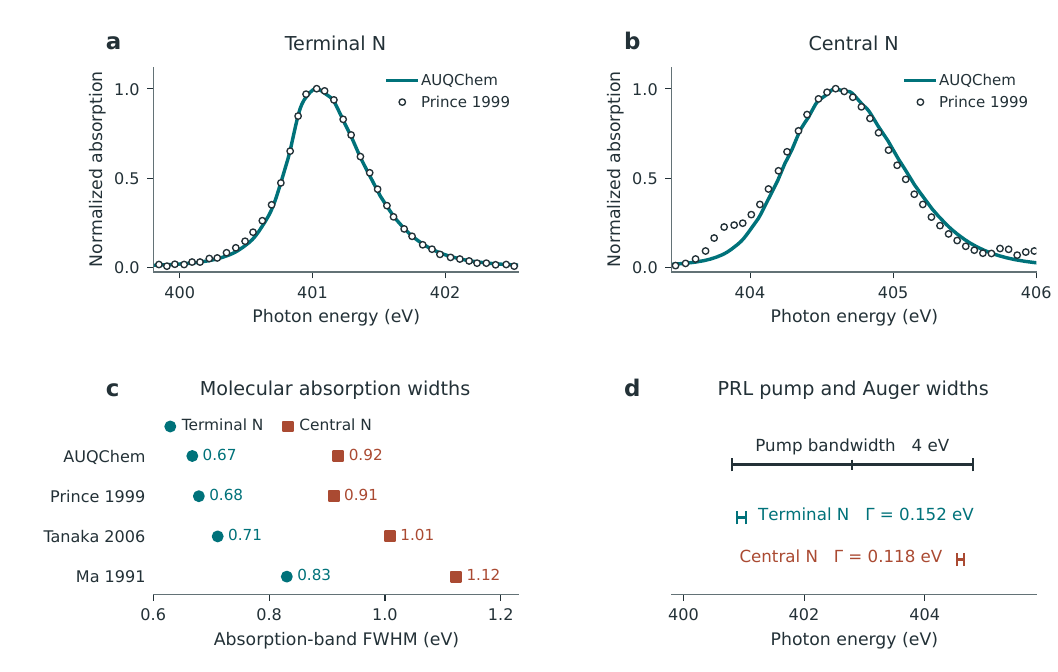}
\caption{Nitrogen-site absorption bands in N$_2$O. \textbf{a,b}, Terminal and central N~$1s\rightarrow\pi^*$ bands compared with the digitized spectrum of Prince et al.~\cite{N2OPrince1999}. Each band is normalized to its maximum. The calculated terminal and central bands are shifted by $+0.61$ and $+0.47$~eV to align with the measured peaks. \textbf{c}, Full widths at half maximum of the calculated bands and of the digitized spectra of Prince et al., Tanaka et al.\ (room-temperature ion yield) and Ma et al.~\cite{N2OPrince1999,N2OTanaka2006,N2OMa1991}. \textbf{d}, The 4~eV pump bandwidth used by Rodr\'iguez-Cuenca et al.\ is centred at 402.8~eV. The shorter bars show the Auger--Meitner decay widths used in that work, 0.152~eV (terminal N) and 0.118~eV (central N), at the respective vertical excitation energies of 400.96 and 404.59~eV~\cite{NNO_PRL2024}.}
\label{fig:n2o-bands}
\end{figure}

With the continuum dipoles evaluated at fixed geometry, let $Q$ denote the product of the electronic pump amplitudes and continuum dipoles that enters the cross term. The moving-nuclei interference in our model is $2\operatorname{Re}[Q S(t)]$, where $S(t)$ includes the complex stretch overlap and the magnitudes of the bend overlaps. After comparison with the published trace we tested $2\operatorname{Re}(Q)|S(t)|^2$, holding the diagonal yields, dipoles, Auger widths and delay origins fixed. The normalized RMS difference fell from 0.053 to 0.042 over 0--7~fs and from 0.023 to 0.0064 over 2--7~fs. The published Supplement gives the interference term in Eq.~(12), the complex nuclear overlap in Eqs.~(27)--(28) and the squared magnitude in the electronic purity in Eq.~(29)~\cite{NNO_PRL2024}. This retrospective test changes both the phase and the magnitude of the interference term. The published trace alone cannot identify the expression used in the original code. We retained the linear dependence on $S(t)$ for the reported prediction. Supplementary Fig.~\ref{fig:n2o-bands} separates the published pump bandwidth (4~eV at 402.8~eV) and terminal/central Auger widths (0.152/0.118~eV) from the widths of the molecular absorption bands \cite{NNO_PRL2024}.

\subsection{Basis, phase and angular checks for continuum photoionization}\label{sec:photo_methods}
The archived ePolyScat output file, \texttt{n2\_3sg\_0.1-50.1eV\_A2.inp.out}, uses a 1.06561~\AA{} bond, a Hartree--Fock target and a Perdew--Zunger correlation--polarization potential \cite{N2Data,ePSproc2016}. We took the reference target basis to be aug-cc-pVQZ. UKRmol+ used the same geometry and 15.58~eV ionization potential. Its initial frozen-target cc-pVDZ model included target virtual orbitals and the neutral ground-state configuration.

\begin{figure}[H]
\centering
\includegraphics[width=\linewidth]{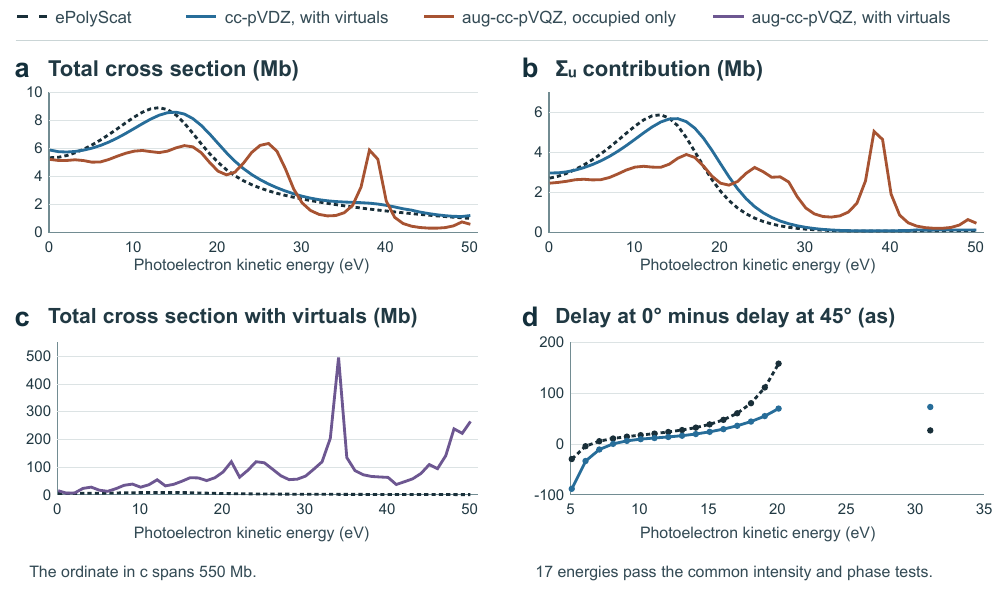}
\caption{\textbf{Sensitivity of the N$_2$ $3\sigma_g^{-1}$ photoionization benchmark to the target and continuum basis.} \textbf{a}, Total and \textbf{b}, $\Sigma_u$ partial cross sections on the 51-point ePolyScat kinetic-energy grid (0.1--50.1~eV). The ePolyScat reference includes a correlation--polarization potential. The UKRmol+ static-exchange calculations use cc-pVDZ with a $10a_0$ sphere or aug-cc-pVQZ with a $15a_0$ sphere, both through $\ell=6$. \textbf{c}, Restoring virtual orbitals in the augmented-basis model produces a 496~Mb maximum on this grid. Its larger ordinate exposes the discrepancy. \textbf{d}, Difference between the one-photon delays at $0^\circ$ and $45^\circ$ to the molecular axis, for light polarized along that axis. Seventeen energies pass the common intensity and phase tests. At 13.1~eV, ePolyScat gives $+27.7$~as and cc-pVDZ UKRmol+ gives $+16.5$~as. The root-mean-square difference over all retained points is 35.0~as. The differentiation procedure is given in Supplementary Methods.}
\label{fig:nitrogen}
\end{figure}

Supplementary Fig.~\ref{fig:nitrogen} tests the effect of enlarging the basis. Restoring target virtual orbitals in the aug-cc-pVQZ calculation produced a spurious 496~Mb maximum and inner-region energies below the neutral reference. Export stopped for two cc-pVQZ variants whose lowest $B_{1u}$ energies lay 0.169 and 0.254~hartree below it for $\ell_{\max}=6$ and 7. Similar overlap conditioning in usable and failed runs left the cause unresolved. Omitting the augmented-basis virtuals removed the spurious maximum, but the sampled peak moved from 26.1 to 38.5~eV on a finer grid (Supplementary Table~\ref{tab:n2models}).

\begin{figure}[H]
\centering
\includegraphics[width=0.88\linewidth]{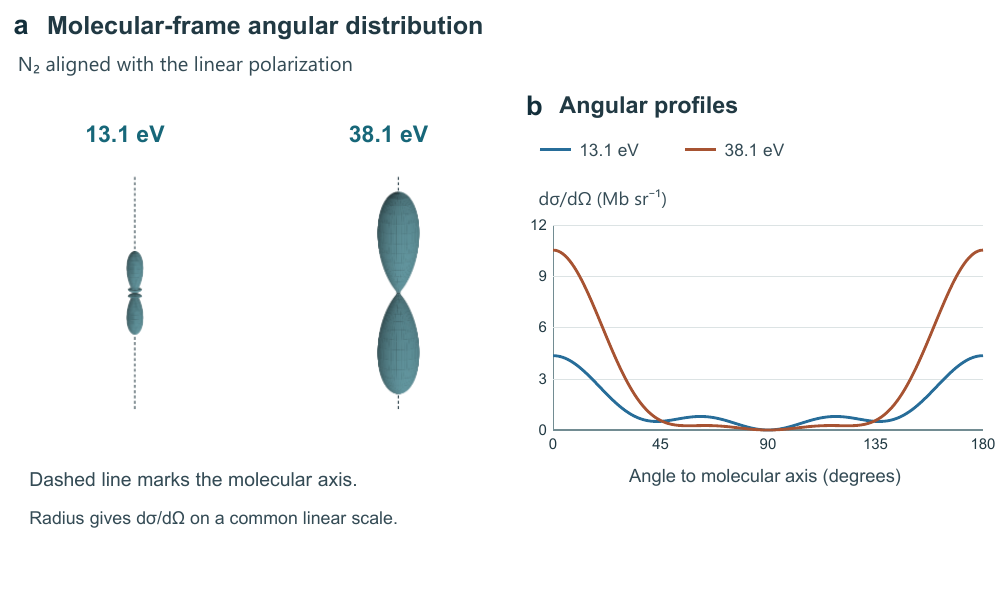}
\caption{\textbf{Molecular-frame angular distributions for aligned N$_2$.} \textbf{a}, The surfaces give the differential $3\sigma_g^{-1}$ photoionization cross section from the occupied-only aug-cc-pVQZ UKRmol+ model, with the electric field along the molecular axis. At 13.1 and 38.1~eV the largest values are 4.36 and 10.55~Mb\,sr$^{-1}$, respectively. Radius varies linearly with the cross section on a common scale. \textbf{b}, Polar cuts through the axially symmetric distribution, computed from the complex $m=0$ dipoles at 181 angles. The integral over solid angle equals three times the orientation-averaged $\Sigma_u$ partial cross section.}
\label{fig:mfpad}
\end{figure}

Supplementary Fig.~\ref{fig:mfpad} gives an angular normalization check on the occupied-only augmented-basis model. For the separate cross-code phase comparison we matched length-gauge dipoles on 51 electron energies from 0.1 to 50.1~eV at 1~eV intervals (maximum grid mismatch 0.93~meV). After conversion to spherical harmonics and spherical dipole components, the axial-symmetry projection was checked. The relative phase of the $\ell=3$ and $\ell=1$ waves was compared where the reference $\ell=3$ magnitude exceeded 1\% of the channel's largest reference $\ell=1$ magnitude. The circular RMS phase residual uses differences wrapped onto $(-\pi,\pi]$. We used the same 51 energies to select among six phase conventions and to evaluate agreement with the reference (Supplementary Table~\ref{tab:diagnostics}). The cross-code comparison also includes differences in the scattering approximations, since the ePolyScat reference includes a correlation--polarization potential while the production UKRmol+ calculation uses static exchange.

For a fixed ionic channel and emission direction, the one-photon group delay is $\hbar\,\partial_E\arg D(E)$ \cite{Rist2021,Baykusheva2017A}. With polarization parallel to the N$_2$ axis, the outgoing $A_\theta$ sums the length-gauge $\Sigma_u$ waves with $Y_{\ell0}(\theta)$. We conjugated the ePolyScat \texttt{DumpIdy} coefficients (initial state as bra) and used outgoing, Coulomb-phase-corrected UKRmol+ amplitudes \cite{ePSprocMFPAD}. The angular contrast cancels any common phase at each energy:
\begin{equation}
  \Delta\tau_{0-45}(E)=\hbar\,\partial_E\arg[A_{0^\circ}(E)A^*_{45^\circ}(E)].
  \label{eq:angular-delay}
\end{equation}
Centred differences used the wrapped phase increments of $C(E)=A_{0^\circ}(E)A_{45^\circ}^*(E)$. For each code, every adjacent pair in the derivative stencil had to satisfy $|\arg[C(E_{i+1})C^*(E_i)]|<\pi/2$. Each directional intensity throughout the stencil also had to exceed 1\% of its own maximum. Both conditions applied to the 2~eV and 0.1~eV sensitivity checks. Seventeen of the 51 energies passed, spanning 5.1--20.1~eV and 31.1~eV. A comparison with laser-assisted interferometry would also require the probe and instrument response.

\subsection{Directional amplitudes and ensemble delay in cyclohexane}\label{sec:cyclohexane}
\begin{figure}[H]
\centering
\includegraphics[width=\linewidth]{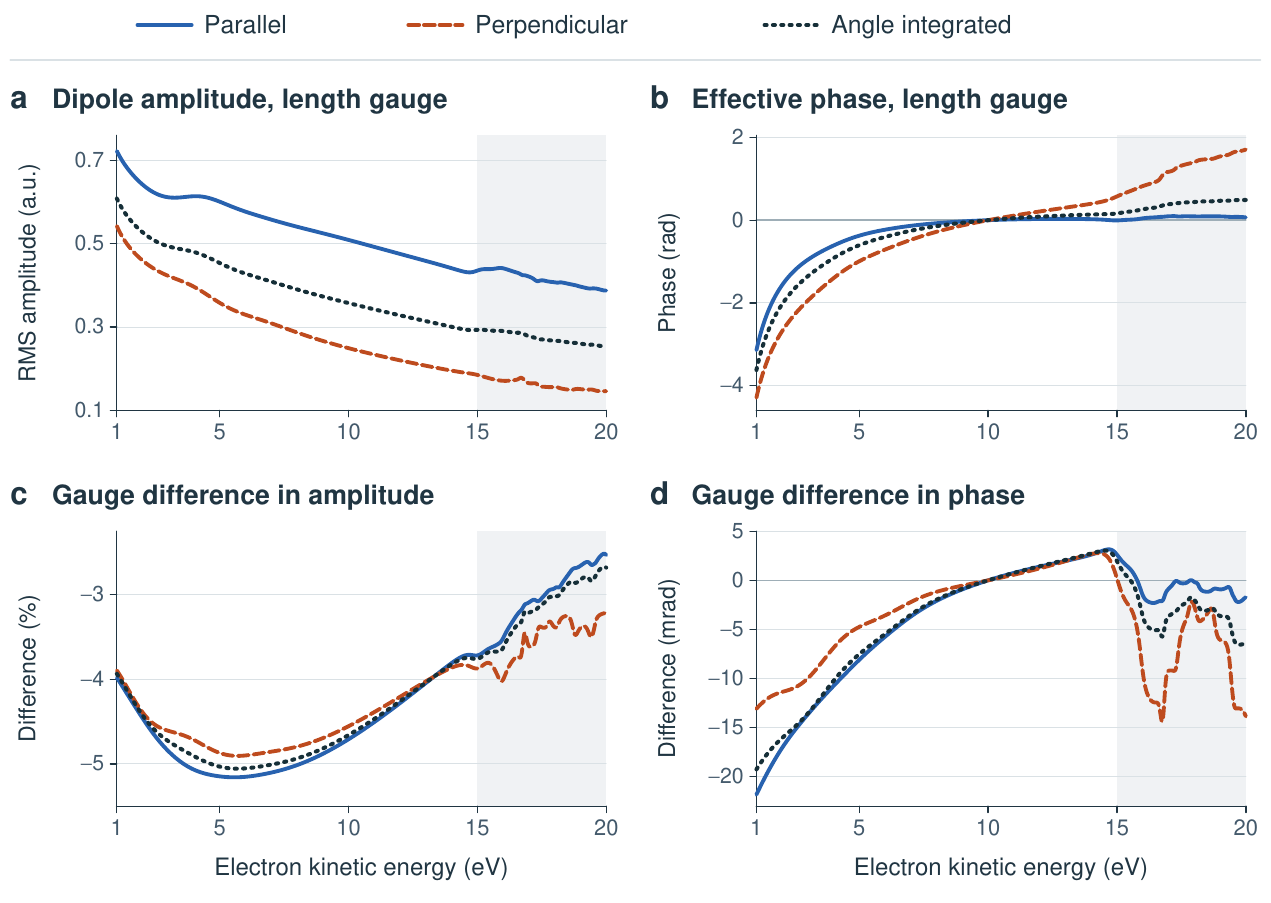}
\caption{\textbf{Angular dependence and gauge sensitivity of cyclohexane C~$1s$ photoionization.}
\textbf{a}, Length-gauge RMS dipole amplitude per carbon hole, averaged over molecular orientations. Parallel and perpendicular refer to the electron direction relative to the light polarization. The angle-integrated result includes an average over emission directions.
\textbf{b}, Effective spectral phase relative to 10~eV, including the Coulomb contribution.
\textbf{c}, Relative change in RMS amplitude, $100(A_{\mathrm{V}}-A_{\mathrm{L}})/A_{\mathrm{L}}$, where V and L denote velocity and length gauges.
\textbf{d}, Phase difference $\phi_{\mathrm{V}}-\phi_{\mathrm{L}}$ in milliradians.
Shading above 15~eV marks possible basis-set pseudoresonances. Article Fig.~5d uses only the unshaded energy interval.}
\label{fig:cyclohexane}
\end{figure}

For randomly oriented cyclohexane we compared emission parallel and perpendicular to the polarization with angle-integrated detection (Supplementary Fig.~\ref{fig:cyclohexane}). Between 1 and 15~eV, the velocity-gauge root-mean-square (RMS) amplitudes were 3.7--5.2\% smaller than the length-gauge amplitudes across these three geometries. The effective phases differed by at most 22~mrad after referencing both gauges to the same energy. We plot the differences directly because the two phase curves nearly coincide on a radian scale.

Article Fig.~5d reports the angle-integrated cross section and the effective spectral phase on the same length-gauge energy grid. For each pair of adjacent energies we formed
\[
 C_i=\sum_{h=1}^{6}\int\!{\rm d}\Omega_k\,
 \left\langle D_h^*(E_i,\Omega_k) D_h(E_{i+1},\Omega_k)\right\rangle_{\rm orient},
 \quad \phi_{\rm eff}(E_{i+1})-\phi_{\rm eff}(E_i)=\arg C_i .
\]
Here $h$ labels the localized carbon hole and $\Omega_k$ the emission direction. We set $\phi_{\rm eff}$ to zero at the grid point nearest 10~eV (9.99745~eV). At 4.99736~eV it is $-0.605$~rad. This phase describes correlations across energies in the ensemble. The phase difference discussed for article Fig.~5c compares two emission directions at one energy for a single hole.

In Supplementary Fig.~\ref{fig:cyclohexane-delay}, the cross section sums the six localized hole channels incoherently at equal electron kinetic energy, averages over molecular orientations and integrates over emission directions using length-gauge dipoles. For the corresponding one-photon delay, we subtract the outgoing singly charged $\ell=1$ Coulomb phase $\sigma_1=\arg\Gamma(2-i/k)$, with $k=\sqrt{2E}$ in atomic units, from the effective phase. The plotted delay is $\hbar\,\Delta(\phi_{\rm eff}-\sigma_1)/\Delta E$ at adjacent-energy midpoints from 1 to 15~eV. Near 5~eV, the native length-gauge cross section is 6.657~Mb at 4.99736~eV and the Coulomb-referenced delay is 74.40~as at the adjacent midpoint of 5.00236~eV. 

\begin{figure}[H]
\centering\includegraphics[width=\linewidth]{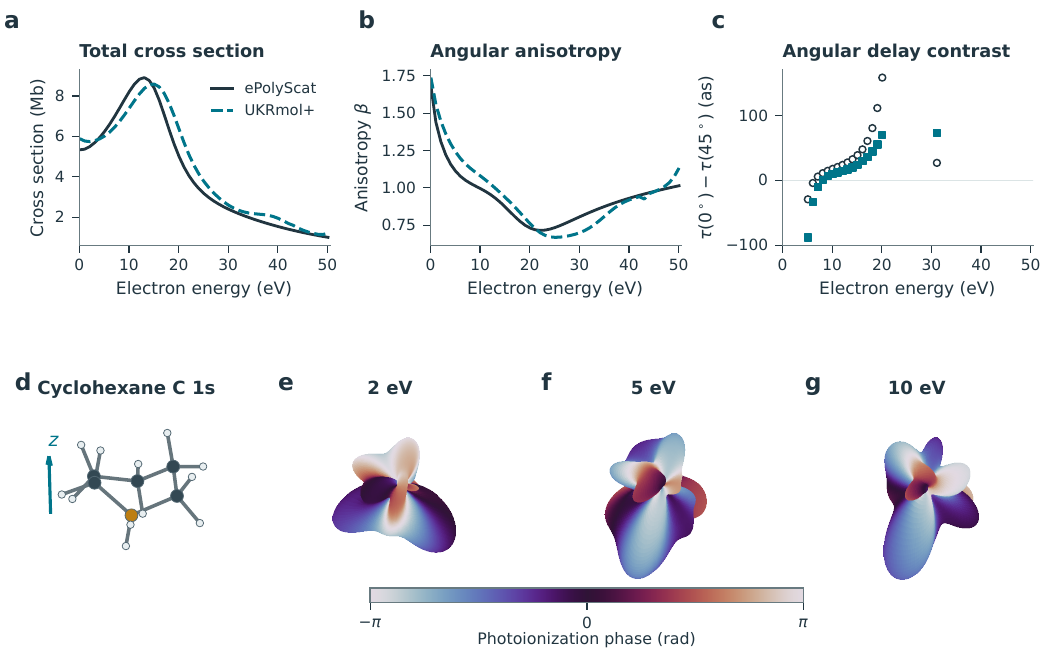}
\caption{Benchmarking photoionization in nitrogen and predicting site-resolved emission in cyclohexane. \textbf{a,b}, Orientation-averaged cross section and angular anisotropy for N$_2$ $3\sigma_g^{-1}$ photoionization calculated in the length gauge on the same 51-point grid. The ePolyScat reference includes correlation and polarization~\cite{N2Data}. \textbf{c}, One-photon delay difference for emission at $0^\circ$ and $45^\circ$ to the molecular axis with parallel light polarization. Open circles mark ePolyScat and solid squares UKRmol+. The cross-section peaks differ by 2~eV. At 13.1~eV the calculated angular-delay differences are $+16.5$~as (UKRmol+) and $+27.7$~as (ePolyScat). The 17 energies shown satisfy the common 1\% intensity floor and phase-increment checks. \textbf{d}, Twist-boat cyclohexane with the selected carbon in gold and the polarization axis $z$ marked. \textbf{e--g}, Calculated velocity-gauge C~$1s$ amplitude at 2, 5 and 10~eV electron kinetic energy. All radii share a common amplitude scale. Colour gives phase in the archived channel convention.}\label{fig:si-continuum-complete}
\end{figure}

Supplementary Fig.~\ref{fig:si-continuum-complete} combines the final N$_2$ cross section, anisotropy and angular delay with common-scale amplitudes for one cyclohexane hole. The fixed-molecule velocity-gauge amplitude maxima at 2, 5, 10 and 15~eV were 0.0653, 0.0706, 0.0692 and 0.0619~atomic units, respectively. For the sphere-radius and partial-wave tests in Supplementary Table~\ref{tab:diagnostics}, we interpolated each cross section onto the reference grid and took the largest relative change. The phase test pooled $|\arg(D_{\rm trial}/D_{\rm ref})|$ for both signs of the $x$ and $z$ polarization axes, using one hole from each symmetry-related pair and points above 10\% of the maximum reference amplitude for that combination over 1--20~eV.

\begin{figure}[H]
\centering
\includegraphics[width=\linewidth,height=.66\textheight,keepaspectratio]{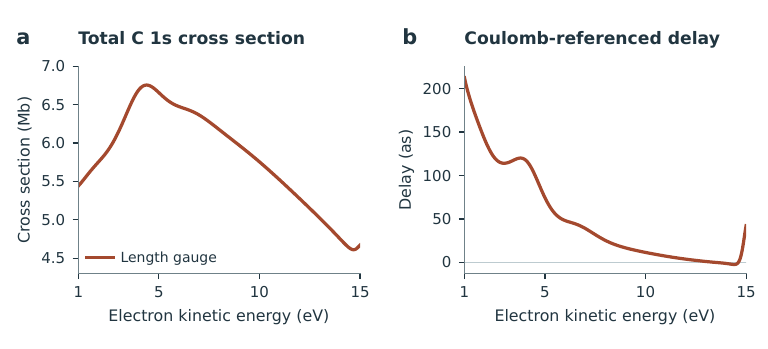}
\caption{C~$1s$ photoionization cross section and photoemission delay of twist-boat cyclohexane. Both panels sum over the six localized carbon holes at equal electron kinetic energy, average over random molecular orientations and integrate over emission directions for linear polarization. Both panels use the length-gauge dipoles from UKRmol+. \textbf{a}, Total molecular cross section in megabarns. \textbf{b}, Effective one-photon delay relative to the $\ell=1$ Coulomb phase of the singly charged residual ion, $\hbar\,\partial_E(\phi_{\mathrm{eff}}-\sigma_1)$. The phase increments are the arguments of adjacent-energy dipole correlations after averaging. The derivative uses adjacent energy pairs and is plotted at their midpoints. Near 5~eV, the length-gauge cross section is 6.66~Mb and the Coulomb-referenced delay is 74~as. Electron energy is measured from the model C~$1s$ ionization threshold. The displayed range is 1--15~eV.}
\label{fig:cyclohexane-delay}
\end{figure}

\subsection{Electronic states and Raman pathways in neutral {\normalfont\itshape p}-aminophenol}\label{sec:pap}
The B3LYP/aug-cc-pVTZ geometry (VWN-RPA local correlation) was a harmonic minimum. The cc-pVDZ pilot used both N and O $1s$ orbitals in RAS1 (at most one hole), ten electrons in eight RAS2 orbitals and twelve RAS3 orbitals (at most one electron). One 34-state RASSI calculation supplied all Cartesian dipoles for 91 off-diagonal pairs in the selected 14-state manifold. Residuals for Hermiticity, reconstruction from atomic-orbital integrals and origin translation were $1.3\times10^{-15}$, $4.4\times10^{-14}$ and $3.2\times10^{-12}$~a.u., respectively.

State character determined assignments when the energy ordering changed. The pilot valence XMS-RASPT2 calculation encountered linear dependence before multistate diagonalization, and some larger-basis pilot windows missed target states. For matched $V_1$-to-N-core and $V_1$-to-O-core transitions, the dipole magnitudes changed from 0.0285 to 0.0272 and from 0.0184 to 0.0172~a.u. on moving from cc-pVDZ to ANO-RCC-VTZP. Both basis and scalar-relativistic treatment changed. The selected reference states of Hua et al.\ include spectral shifts, so we compared spacings after registering the first feature within each edge \cite{Hua2016PAP}.

The 40-state ANO-RCC-VTZP Raman calculation used RASSCF/RASSI excitation energies and signed
Cartesian transition dipoles. We aligned the nitrogen and oxygen core manifolds to the corresponding
reference bands and used the unshifted valence energies. Each Raman pathway contains the product of
a ground-to-core and a core-to-valence transition dipole~\cite{Biggs2012SXRS}. In the separate
XMS-RASPT2 calibration, the unshifted first bright nitrogen and oxygen lines lay at 402.04 and
535.88~eV. Article Fig.~6a--d shows the absorption spectra and transition dipoles. The first bright N and O transitions were aligned to 401.10 and 534.65~eV, respectively~\cite{Aniline2007,Francis1992Phenol}. For aniline and phenol, the respective shifts were $-4.23$ and $-4.46$~eV. For {\normalfont\itshape p}-aminophenol the N and O shifts were $-0.94$ and $-1.23$~eV at XMS-RASPT2 and $-2.08$ and $-2.12$~eV at SA-RASSCF. The calculated core spectra used a Gaussian FWHM of 0.70~eV.

\begin{figure}[H]
\centering\includegraphics[width=\linewidth]{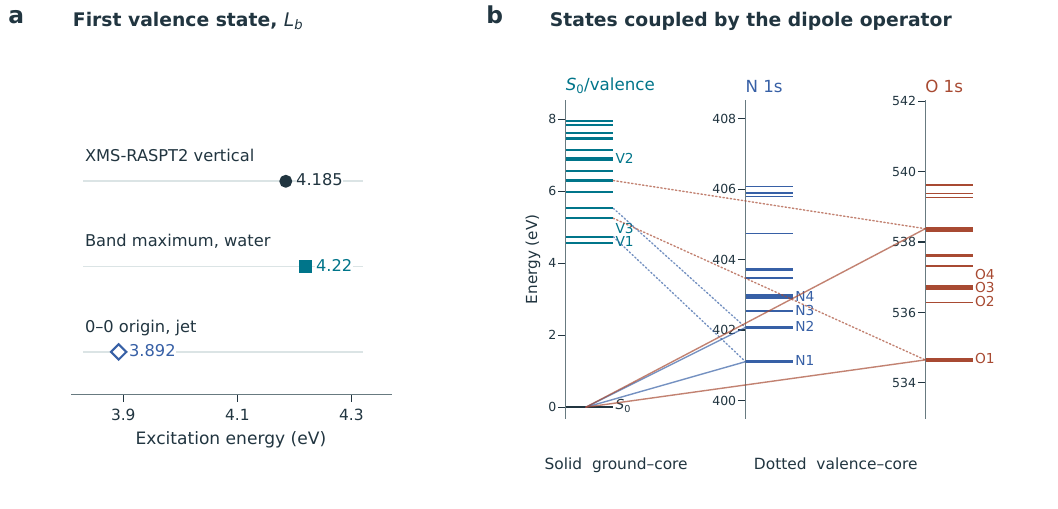}
\caption{Valence energies and core--valence couplings of neutral {\normalfont\itshape p}-aminophenol. \textbf{a}, Calculated vertical $L_b$ excitation energy at XMS-RASPT2, the aqueous absorption-band maximum and the jet-cooled $0$--$0$ origin~\cite{Weast1976Aminophenol,Capello2016AminophenolOrigin}. These measurements probe different environments and definitions of the transition energy. \textbf{b}, RASSCF/RASSI ground and valence states and the N and O core manifolds, shown on separate energy axes. Core energies are aligned to the parent reference bands. Solid lines link the ground state to the two core states with the largest oscillator strengths at each edge. Dotted lines connect those core states to their strongest valence dipole partners.}\label{fig:dipoles-supp}
\end{figure}

The same-edge spectra in article Fig.~6e use 500~as pump and probe pulses centred at 399.0~eV (N edge) or 532.5~eV (O edge). They are normalized separately and compare dominant Raman shifts (4.73 and 5.25~eV, respectively), not absolute strengths between the edges. In the two-colour CARS calculation, the pump was fixed at the first aligned core line of one edge, the Stokes frequency was varied and the probe was scanned across the other edge. The two maps in article Fig.~6f share a single intensity normalization. Both axes use Gaussian broadening of 0.20~eV FWHM. With the pump at the N edge and the probe at the O edge, the maximum occurs at a Raman shift of 7.85~eV and a probe energy of 528.87~eV. With the edges reversed, the corresponding energies are 5.25 and 396.84~eV. Supplementary Fig.~\ref{fig:dipoles-supp} compares different measures of the first valence excitation and identifies the strongest valence partners of the brightest core states.

\subsection{Solvent embedding, RIXS and paired dynamics of ferricyanide}\label{sec:ferri}
\begin{figure}[H]
\centering
\includegraphics[width=\linewidth,height=.66\textheight,keepaspectratio]{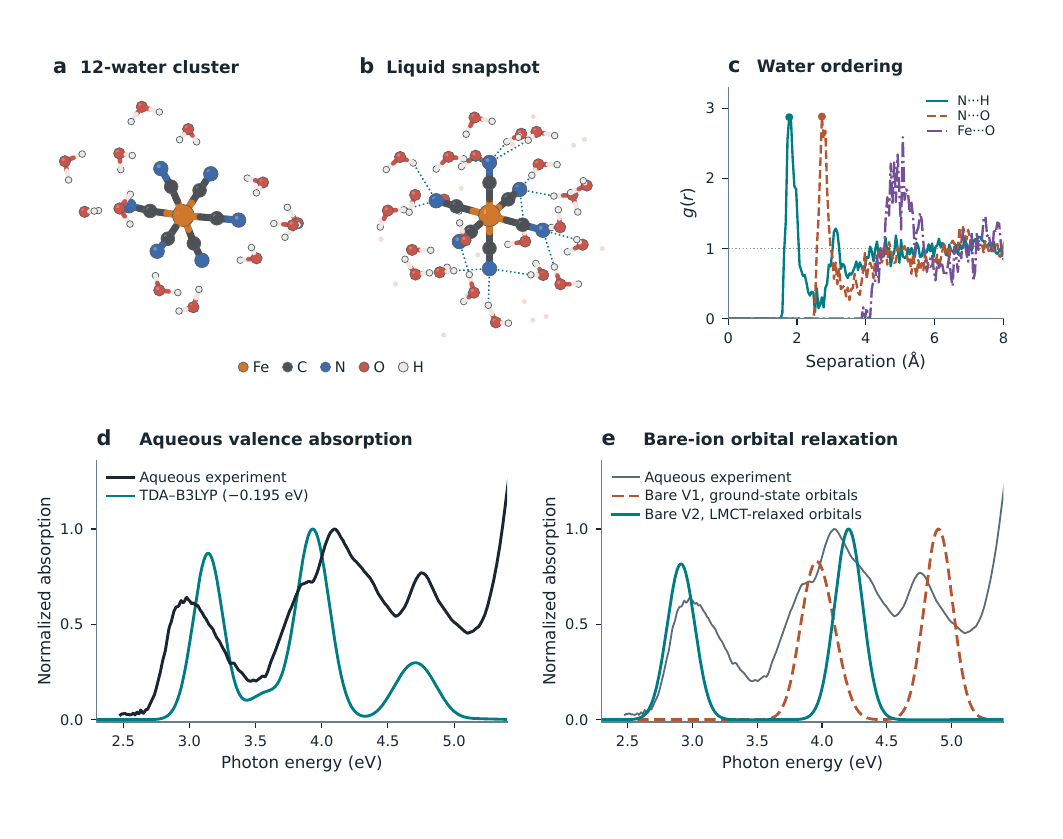}
\caption{Hydration and optical absorption of ferricyanide. \textbf{a}, Lowest-energy twelve-water cluster obtained with GFN2-xTB. \textbf{b}, Representative liquid configuration. The 23 waters with an O atom within 3.3~\AA{} of a terminal N are shown in full. Faint O sites mark 20 more waters between 3.3 and 5.0~\AA{}. Dashed lines mark N$\cdots$H contacts shorter than 2.4~\AA{}. \textbf{c}, Radial distribution functions from 20 liquid configurations. On average, each terminal N had 3.44 water O atoms within 3.3~\AA{}. \textbf{d}, Measured aqueous absorption~\cite{reinhard_ferricyanide_2023} and TDA-B3LYP averaged over 20 equally weighted embedded configurations. The original trace (dashed) and the same trace displaced by $-0.195$~eV (solid) share a single intensity normalization. \textbf{e}, Unshifted bare-ion spin--orbit XMS-RASPT2 with ground-state and LMCT-relaxed orbitals, with the aqueous measurement as a reference. Calculations use 0.25~eV Gaussian broadening (full width at half maximum). Spectra were normalized to their maxima between 2.5 and 5.0~eV before applying any offset.}
\label{fig:ferri-hydration}
\end{figure}

\textbf{Hydration and optical calibration.} OpenMM sampled the rigid ion at 300~K in 2,063 TIP3P waters with three K$^+$ counterions. Water and counterion charges provided the electrostatic embedding. We used ten configurations to evaluate the vertical detachment energy and 20 configurations separated by 50~ps to average the optical spectra. The first water H and O radial-distribution peaks about terminal cyanide N were at 1.78 and 2.73~\AA{}, respectively (Supplementary Fig.~\ref{fig:ferri-hydration}a--c). Only liquid embedding placed electron detachment above the measured 2.98~eV ligand-to-metal charge-transfer (LMCT) band (Supplementary Table~\ref{tab:ferri-method}). The unshifted aqueous TDA-B3LYP bands at 3.335 and 4.125~eV were compared with measured peaks at 2.98 and 4.09~eV \cite{reinhard_ferricyanide_2023}. Equal weighting of the two maxima gave a $-0.195$~eV plotting shift. The residuals were $+0.16$ and $-0.16$~eV because the calculated band separation was too small. Ground-state orbitals gave embedded XMS-RASPT2 maxima at 4.48 and 5.20~eV with reversed relative heights. At fixed bare-ion geometry, LMCT orbital relaxation moved the maxima from 3.96 and 4.90~eV to 2.91 and 4.21~eV (Supplementary Fig.~\ref{fig:ferri-hydration}e). The relaxed bare-ion calculation provided the valence reference for dynamics.

\textbf{RIXS energy and intensity.} We combined XMS-RASPT2 energies and spin--orbit RASSI states in a coherent Kramers--Heisenberg sum. The bare-ion calculation used relaxed core orbitals and the ANO-RCC-VTZP basis. Three embedded configurations probed the static effect of the solvent. Increasing the number of bare-ion states changed the map by more than the 5\% convergence threshold. The compact aqueous model omitted couplings across root windows (Supplementary Table~\ref{tab:ferri-method}). We compared the partial fluorescence yield (PFY) and energy-loss spectra at two incident energies with the aqueous measurements of Kunnus et al.~\cite{Kunnus2016Fe} (article Fig.~7).

\textbf{Digitization and energy calibration.} We digitized the experimental map from Fig.~3A1 of Kunnus et al.~\cite{Kunnus2016Fe}. Annotations covered 11.8\% of the pixels. For display we assigned each obscured pixel the nearest readable intensity. We digitized the experimental PFY separately from their Fig.~3C1 and the energy-loss spectra from their Figs.~6A1 and 6A2. We integrated the calculated intensity over energy losses from $-4.00$ to 11.95~eV for the PFY. The incident-energy shifts were $-3.24$~eV for the bare ion and $-4.53$~eV for the $C_1$ control. We applied the latter shift to all three embedded configurations. Each map and PFY curve was normalized to its own maximum. We normalized each calculated energy-loss cut to its full maximum and retained the published scaling of the experimental points.

\textbf{Comparison with experiment.} After alignment at 705.6~eV, the aqueous second PFY maximum was 709.95~eV (measured 710.35~eV). At 705.6~eV the bare-ion inelastic-to-elastic peak-height ratio was 0.52, compared with 0.47 measured and 0.28 in the published calculation. At 710.0~eV the aqueous higher-loss band was at 8.40~eV, within the measured 8.4--8.5~eV range, but too weak. The published calculation gave 7.85~eV at 709.8~eV incidence. At 712.4~eV both our models gave about 5\% of maximum PFY, compared with 60\% measured. We omitted the 712.5~eV cut because normalizing it to its own maximum would obscure the underestimate of the yield at this resonance. At unchanged solute geometry, adding the water and counterion charges shifted the first PFY maximum by $-0.024\pm0.005$~eV (mean and SD, three configurations). The normalized maps differed by 0.69\% of peak intensity in RMS over 704--716~eV incidence.

\begin{figure}[H]
\centering
\includegraphics[width=\linewidth,height=.66\textheight,keepaspectratio]{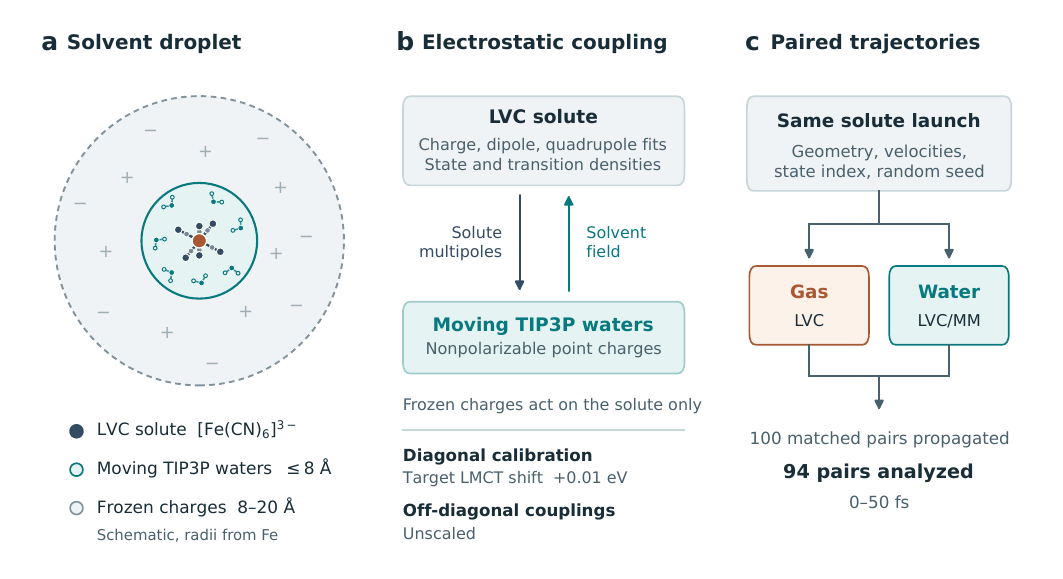}
\caption{Electrostatic QM/MM model for the paired ferricyanide trajectories. \textbf{a}, Schematic of the solvent droplet, equilibrated for 4~ps at 300~K around the launch geometry using the solute ground-state field. Nonpolarizable TIP3P waters with O atoms initially within 8~\AA{} of Fe are mobile. The outer shell extends to 20~\AA{} and contributes fixed charges to the solute Hamiltonian. \textbf{b}, The solvent field acts on multipoles fitted to the solute's state and transition densities, and the instantaneous solute state changes the electrostatic forces on the mobile waters. Diagonal differences from the ground-state fit are scaled by 0.157 to reproduce the calculated aqueous LMCT shift of $+0.01$~eV. Off-diagonal solvent couplings use the fitted multipoles directly. In the subtractive QM/MM scheme, OpenMM supplies water--water interactions and solute--water Lennard-Jones terms. \textbf{c}, Gas-phase and aqueous runs share the initial solute coordinates, velocities, state index and random seed. Of 100 matched pairs propagated over 0--50~fs, 94 passed the checks for the paired analysis.}
\label{fig:ferri-qmmm}
\end{figure}

\textbf{Solvent coupling and trajectory exclusions.} We used the subtractive LVC/MM implementation in SHARC~\cite{PoloniusLVCMM_2023,MaiSHARC4_2026}. The solute Hamiltonian combined XMS-RASPT2 energies with RASCI interstate couplings. OpenMM supplied water--water forces and solute--water Lennard--Jones interactions~\cite{OpenMM82024}. Solute state and transition multipoles were fitted to frozen-orbital RASCI densities at the Franck--Condon geometry. Scaling each state's diagonal difference from the ground-state multipoles by 0.157 reproduced the independently calculated aqueous LMCT shift of $+0.01$~eV (unscaled, about $+0.3$~eV). Off-diagonal couplings kept their fitted values. We propagated the 66--69 TIP3P waters with O atoms initially within 8~\AA{} of Fe. To limit computational cost, we kept the outer charges fixed out to 20~\AA{} while retaining their electrostatic field. In a separate 6--20~\AA{} droplet scan, the maximum bright--dark solvent coupling varied from 99 to 337~meV with no converged trend. The scan does not establish convergence with respect to the mobile radius. The finite solvent radius, the scaling of the diagonal multipoles and the unscaled off-diagonal multipoles are assumptions of the comparison (Supplementary Fig.~\ref{fig:ferri-qmmm}). The matched-pair design reduces the variability associated with sampling the initial solute conditions; it does not remove uncertainties associated with this solvent model.

The 5~fs, 3.29~eV pump lay 0.12~eV above the first absorption band of the vibronic model, matching the detuning of 400~nm from the measured band. Paired water/gas launches shared solute coordinates, velocities, state index and random seed. Five water trajectories failed the electronic propagation-fidelity test near a hop, including one with too little bright-state amplitude for a sign-flip control. A sixth had a dipole residual after phase recovery. Pointwise bootstrap intervals use the 94 remaining pairs over 0--50~fs. At 20~fs, the mean dark $^2T_{1g}$ population was 0.27 in water and 0.17 in the bare-ion reference (paired difference 0.10, 95\% bootstrap interval 0.06--0.14). The integrated bright-to-dark population transfer over 50~fs was similar in water and in the bare ion (0.33 and 0.35, respectively). At 50~fs, the ground-state population was 0.34 in water and 0.13 in the reference (paired difference 0.21, 95\% bootstrap interval 0.12--0.30). The intervals quantify sampling uncertainty for the retained pairs and the chosen model. Movie~4 shows a separate aqueous pilot.

\textbf{Population-weighted probe model.} We calculated difference absorption for the two ensembles separately. With $p_j^{(e)}(t)$ denoting the diabatic population of state $j$ in environment $e$ and $A_j^{\rm bare}(E)$ the corresponding bare-ion absorption spectrum, the model is
\[
  \Delta A^{(e)}(E,t)=
  \sum_j p_j^{(e)}(t) A_j^{\rm bare}(E)-A_g^{\rm bare}(E),
  \qquad e\in\{\text{water},\text{bare ion}\},
\]
where $g$ denotes the ground state. The model uses state populations, not electronic coherences, and neglects direct solvent- and geometry-induced changes in the state-specific probe spectra. At Fe $L_3$, the spectator approximation assigns the two LMCT states the same spectrum because both have nominal $d^6$ character. At the N $K$ edge, the ligand-hole model with common final states places the dark and bright LMCT features 4.0 and 3.2~eV, respectively, below the ground-state pre-edge. Article Fig.~8e plots energies relative to that pre-edge. Its colour scale is normalized to the largest aqueous transient over the full energy and time window. The calculated separation is a prediction of this probe model, not a measured solvated-state splitting. A prospective N $K$-edge measurement with sufficient spectral and temporal resolution would test whether the predicted low-energy signal tracks the early redistribution of population.

\subsection{Numerical settings and validation}\label{sec:settings}
Supplementary Tables~\ref{tab:cbu-methods}--\ref{tab:ferri-method} give calculation settings for the four challenges. Supplementary Table~\ref{tab:n2models} records the nitrogen model variants, and Supplementary Table~\ref{tab:diagnostics} gives observable-level reconstruction and convergence tests.

\newenvironment{AUQSiSettings}[2]{%
  \centering\small
  \setlength{\tabcolsep}{0pt}%
  \renewcommand{\arraystretch}{1.12}%
  \begin{tabular}{@{}>{\raggedright\arraybackslash}p{.155\linewidth}%
    @{\hspace{.021\linewidth}}>{\raggedright\arraybackslash}p{.400\linewidth}%
    @{\hspace{.021\linewidth}}>{\raggedright\arraybackslash}p{.403\linewidth}@{}}
  \toprule
  \textbf{Stage} & \textbf{#1} & \textbf{#2} \\
  \midrule
}{\bottomrule\end{tabular}}

\begin{table}[!htbp]
\caption{Cyclobutanone ensemble selection, trajectory handover and diffraction settings.}
\label{tab:cbu-methods}
\begin{AUQSiSettings}{Parameters}{Selection or check}
Pump & PySCF MP2/aug-cc-pVDZ Wigner ensemble, 295~K. Measured puckering potential~\cite{ScharpenLaurie1968}. &
$+0.195$~eV static shift. Oscillator-strength weighting with a 6.199~eV Gaussian (0.10~eV FWHM) selected 30/200 geometries, all $S_2$. \\
\addlinespace[3pt]
Hopping & OpenMolcas SA3-XMS-CASPT2(8,8)/aug-cc-pVDZ (singlets). SHARC~4.1 overlap-based hopping, 0.5~fs~\cite{OpenMolcas2019,SHARC41Release2026}. &
Launch-energy agreement with pump selection: $\leq4\times10^{-8}\,E_h$ for all 30 geometries. \\
\addlinespace[3pt]
$S_0$ handover & Usual criterion: 5~fs on $S_0$, $S_1-S_0>1$~eV. Broken-symmetry B3LYP/def2-TZVP selected from nine method/basis combinations. &
Ring opening: 0.10~eV RMS versus XMS-CASPT2. Ketene + ethylene: 0.41~eV below the CCSD(T) asymptote. \\
\addlinespace[3pt]
Products & Modal bond graph in a 100~fs window centred at 1.10~ps. &
Product denominator: 26/30 trajectories at 1.10~ps. Completion at 2.10~ps: 23/30. \\
\addlinespace[3pt]
Diffraction & Elastic independent-atom model, ELSEPA amplitudes~\cite{ELSEPA2005}. Zero delay at pump centre. &
Electron energy/Gaussian response: SLAC 4.3~MeV/190~fs, Shanghai 3.0~MeV/130~fs. Prompt inelastic signal omitted. \\
\end{AUQSiSettings}
\end{table}

\begin{table}[!htbp]
\caption{N$_2$O active spaces, propagation checks and probe definitions.}
\label{tab:n2o-methods}
\begin{AUQSiSettings}{Electronic or nuclear model}{Controls and comparison}
Core surfaces & OpenMolcas two-state RASSCF/XMS-CASPT2, ANO-L-VQZP, 16 electrons/12 orbitals. At most one hole across both N~$1s$ orbitals~\cite{OpenMolcas2019}. &
Electronic checks passed at all 437 geometries with a $0.5\,E_h$ imaginary shift. \\
\addlinespace[3pt]
Propagation & Split operator for two coupled stretches, separate one-dimensional bend. &
Renormalizer matrix-product states on sixth-order stretch fits: maximum purity difference $8.1\times10^{-4}$~\cite{RenormalizerSource}. \\
\addlinespace[3pt]
Dyson orbitals & OpenMolcas RASSI from state-averaged RASSCF references mixed by XMS-CASPT2 (ANO-L-VQZP). &
Core-excited neutral/double-core-hole cation: 16/15 active electrons. RAS1: both N~$1s$ orbitals. RAS2: ten orbitals. \\
\addlinespace[3pt]
Photoelectrons & Python length-gauge continuum, energy-normalized $Z=1$ Coulomb waves through $\ell=30$. Hydrogenic cross sections and partial-wave convergence checked. &
0.7~fs pump/probe. Emission along polarization, perpendicular to molecular axis. Peak-normalized traces at 395.02~eV (here) and 396~eV (published)~\cite{NNO_PRL2024}. \\
\addlinespace[3pt]
Absorption & Fourier transform of stretch and bend autocorrelations at 295~K with lifetime and instrumental broadening. &
Terminal/central FWHM (eV): 0.67/0.92 calculated, 0.68--0.83/0.91--1.12 measured~\cite{N2OPrince1999,N2OTanaka2006,N2OMa1991}. \\
\end{AUQSiSettings}
\end{table}

\begin{table}[!htbp]
\caption{Continuum basis sets, phase checks and Raman state manifold.}
\label{tab:dipoles-method}
\begin{AUQSiSettings}{Production settings}{Selection or comparison}
N$_2$ continuum & PySCF restricted HF/cc-pVDZ, UKRmol+ static exchange, $R=10a_0$, $\ell_{\max}=6$. Length gauge, 51 energies (0.1--50.1~eV)~\cite{N2Data}. &
Cross-section RMS difference 0.58~Mb. $0^\circ/45^\circ$ delay: 17 energies, 35~as RMS. Both codes: 1\% floor in each direction and $|\Delta\arg(A_0 A_{45}^*)|<\pi/2$ at each adjacent-energy step in the derivative stencil. \\
\addlinespace[3pt]
Cyclohexane continuum & Twist-boat, six coupled C~$1s$ holes, UKRmol+ static exchange/cc-pVDZ, $R=13a_0$, $\ell_{\max}=6$. Gauge, radius and partial-wave cutoff varied. &
Velocity gauge for site-resolved surfaces. Supplementary Fig.~\ref{fig:cyclohexane-delay}: length gauge, six-hole sum, random orientations, angle integration. Delay subtracts the outgoing $\ell=1$ Coulomb phase. \\
\addlinespace[3pt]
N/O calibration & OpenMolcas SA-RASSCF/XMS-RASPT2; cc-pVDZ parent-compound benchmarks and ANO-RCC-VTZP target calculation. Parent valence-band maxima read after 0.05~eV Gaussian broadening. Core-edge curves in article Fig.~6a,b use 0.70~eV FWHM. &
First bright lines aligned separately to aniline N at 401.10~eV and phenol O at 534.65~eV~\cite{Aniline2007,Francis1992Phenol}. \\
\addlinespace[3pt]
Raman manifold & Neutral {\normalfont\itshape p}-aminophenol, fixed-geometry sum over states using RASSCF/RASSI excitation
energies and signed Cartesian dipoles. &
1 ground, 15 valence and 12 core states per edge: 40 states, 780 distinct off-diagonal pairs. \\
\end{AUQSiSettings}
\end{table}

\begin{table}[!htbp]
\caption{Ferricyanide solvent sampling, convergence limits and probe models.}
\label{tab:ferri-method}
\begin{AUQSiSettings}{Parameters or assumptions}{Check or scope}
Hydration & GFN2-xTB: 60 starts per cluster size~\cite{GFN2xTB2019}. OpenMM: rigid doublet solute, 2,063 TIP3P waters, three K$^+$, 300~K~\cite{OpenMM82024}. &
200~ps equilibration, 20 configurations 50~ps apart. Static embedding: whole-water charges and K$^+$ within 20~\AA{} of Fe. \\
\addlinespace[3pt]
Detachment & Vertical CAM-B3LYP/def2-TZVP $\Delta$SCF. &
Bare ion $-3.98$~eV, twelve-water clusters 0.94--1.21~eV, liquid $7.51\pm0.45$~eV (mean $\pm$ SD, ten configurations). \\
\addlinespace[3pt]
Optical spectra & TDA-B3LYP and spin--orbit XMS-RASPT2 on 20 embedded configurations. Bare-ion XMS-RASPT2 with LMCT-relaxed orbitals. &
Aqueous TDA maxima 3.335/4.125~eV (display offset $-0.195$~eV). Unshifted bare-ion relaxed maxima 2.91/4.21~eV. \\
\addlinespace[3pt]
Fe $L_3$ RIXS & Relaxed-core bare-ion XMS-RASPT2/ANO-RCC-VTZP, spin--orbit RASSI, coherent Kramers--Heisenberg sum. Largest manifold: 2,496 core and 352 valence spin--orbit states. &
Largest two manifolds exceeded 5\% map-change criterion. Bare-ion and embedded models underestimate the 712.4~eV resonance. \\
\addlinespace[3pt]
Charge control & Fixed solute geometry, $C_1$ embedding. XMS-RASPT2 windows of $\leq40$ roots on RASCI references, interwindow couplings omitted. &
First partial-fluorescence-yield maximum with versus without charges: $-0.024\pm0.005$~eV (mean $\pm$ SD, three configurations). \\
\addlinespace[3pt]
Paired dynamics & SHARC LVC, 76 spin components/31 modes. XMS-RASPT2 energies, RASCI couplings. Solute multipoles, TIP3P waters with O initially within 8~\AA{} of Fe allowed to move, fixed outer charges to 20~\AA{}~\cite{SHARC41Release2026}. &
0.25~fs step, 50~fs analysis. 94/100 matched gas/water pairs passed electronic-coefficient checks. Pointwise 95\% paired bootstrap intervals. \\
\addlinespace[3pt]
Electronic density & One aqueous pilot. Density and ELF from trajectory amplitudes and frozen-orbital RASCI transition densities at the Franck--Condon geometry. &
Changes relative to the lowest state of ground-state $^2T_{2g}$ character. \\
\addlinespace[3pt]
Transient probes & Each ensemble's populations weight the same bare-ion spectra. Fe $L_3$: CI-only ground state and $d^6$ spectator LMCT. N $K$: one-electron ligand-hole probe, common final states. &
Identical Fe spectra for bright and dark LMCT states. Dark-state N feature predicted 4.0~eV below the ground-state pre-edge. \\
\end{AUQSiSettings}
\end{table}

\begin{table}[!htbp]
\centering
\caption{N$_2$ photoionization benchmark settings and sampled maxima on the common energy grid. Energies are photoelectron kinetic energies. The augmented-basis calculation with virtual orbitals is shown as a numerical failure. The $\Sigma_u$ column gives the symmetry-resolved maximum and can occur at a different energy from the maximum of the total.}
\label{tab:n2models}
\small
\begin{tabularx}{\linewidth}{@{}Xcccc@{}}
\toprule
\textbf{Model} & $a$ (bohr) & $\ell_{\max}$ &
\shortstack{Total maximum\\(eV, Mb)} & \shortstack{$\Sigma_u$ maximum\\(eV, Mb)} \\
\midrule
ePolyScat, HF + PZ & n/a & $12^*$ & 13.1, 8.90 & 13.1, 5.87 \\
UKRmol+, cc-pVDZ + virtuals & 10 & 6 & 15.1, 8.58 & 15.1, 5.68 \\
UKRmol+, aug-cc-pVQZ + virtuals & 15 & 6 & 34.1, 496$^\dagger$ & 34.1, 459$^\dagger$ \\
UKRmol+, aug-cc-pVQZ, occupied only & 15 & 6 & 26.1, 6.35 & 38.1, 5.05 \\
\bottomrule
\end{tabularx}

\noindent\scriptsize $^*$ ePolyScat uses \texttt{LMaxK}=12 for the scattering solutions and \texttt{LMax}=30 for the wavefunction expansion. UKRmol+ reports the continuum-basis cutoff. $^\dagger$ The spurious maximum coincided with inner-region energies below the neutral reference.
\end{table}

\begin{table}[!htbp]
\centering\small
\caption{Numerical checks for the photoionization workflows. Cross-code comparisons use the common electron kinetic-energy grid. The cyclohexane radius and partial-wave cross-section tests use the velocity gauge over 1--15~eV; the corresponding phase diagnostic uses 1--20~eV.}
\label{tab:diagnostics}
\begin{tabularx}{\linewidth}{@{}>{\raggedright\arraybackslash}p{0.17\linewidth}>{\raggedright\arraybackslash}X>{\raggedright\arraybackslash}p{0.33\linewidth}@{}}
\toprule
System & Quantity or change tested & Difference or sensitivity \\
\midrule
N$_2$ & Initial cc-pVDZ calculation versus ePolyScat & Cross-section RMS 0.584~Mb, maximum relative difference 27.0\%, $\beta$ RMS 0.0768 \\
N$_2$ & Augmented basis, occupied-only and virtual-inclusive models versus ePolyScat & Cross-section RMS 1.719 and 115.07~Mb, respectively \\
N$_2$ & Occupied-only model, reconstructed versus native DIPELM cross section & Maximum relative error $4.0\times10^{-5}$ \\
N$_2$ & Relative $\ell=3$ to $\ell=1$ phase after retrospective convention selection & Circular RMS 0.332~rad ($\Sigma_u$), 0.075~rad ($\Pi_u$) \\
N$_2$ & Angular delay contrast at 13.1~eV with alternative derivative steps & $+28.2$~as (ePolyScat, 2~eV), $+16.4$~as (UKRmol+, 0.1~eV) \\
Cyclohexane & Raise $\ell_{\max}$ from 6 to 7 at 13~bohr & Cross-section change $\leq 2.7\%$. Median and 95th percentile phase changes 0.009 and 0.062~rad \\
Cyclohexane & Refit the continuum at 12, 14 and 15~bohr versus 13~bohr & Maximum relative cross-section changes 5.3\%, 2.3\% and 1.7\%, respectively \\
\bottomrule
\end{tabularx}
\end{table}

\clearpage
\section{Software and computational resources}\label{sec:resources}
\subsection{Software}
The principal model was \texttt{us.anthropic.claude-opus-5-5}. We ran Claude Code on the SLAC Shared Science Data Facility (S3DF) at medium, high or xhigh reasoning effort~\cite{SLACClaudeCode,S3DF}. The cyclobutanone calculation used Claude Code client version 2.1.272. The agent prepared Slurm inputs and restart commands. The researcher submitted jobs that required a separate Slurm shell. During manuscript preparation we used OpenAI Codex to check numerical values against calculation outputs, assemble figures and check references.

The cyclobutanone calculations used PySCF 2.15.0, OpenMolcas 26.06 and SHARC 4.1~\cite{PySCF2020,OpenMolcas2019,SHARC41Release2026}. For the N$_2$O calculations, we used Renormalizer to propagate the stretching modes independently~\cite{RenormalizerSource}. The scattering calculations used UKRmol-in 3.3.0, UKRmol-out 3.3.0.1 and GBTOlib 4.0.0~\cite{UKRmol2020}. For ferricyanide, we optimized hydration clusters with GFN2-xTB~\cite{GFN2xTB2019}. OpenMM 8.6.1 supplied water--water interactions and solute--water Lennard--Jones forces~\cite{OpenMM82024} and SHARC 4.1 for the dynamics.

\subsection{CPU allocation and time estimates}
Article Table~1 includes work recorded through 01:23~UTC on 6 December 2026. We multiplied the number of allocated CPU cores by elapsed time for each Slurm job and summed over attempts, including failed jobs. Work outside Slurm was excluded. We report shared computing tasks and skill development separately. We could not verify the CPU allocation for that category against Slurm records.

We estimated researcher time by assigning five minutes to each counted prompt and adding the time to the next prompt in the same session if the interval was at most 30~min. We excluded messages sent while the agent was responding. To estimate agent activity, we summed intervals of up to 10~min between recorded events, including time spent waiting for tools. Concurrent sessions can overlap, as can researcher and agent time. These estimates cannot establish elapsed time saved relative to a conventional calculation.

\subsection{Model costs}\label{sec:modelcost}
We applied model-specific list prices to the recorded token counts~\cite{AnthropicPricing2026,AnthropicPricingDocs}. Counts include work delegated to other agent instances and include reasoning tokens in the output. Let $I$ and $O$ denote uncached input and output tokens, $W_5$ and $W_1$ the tokens written to five-minute and one-hour caches, respectively, and $R$ the tokens read from cache. For Opus 5.5, the estimated cost in US dollars was
\begin{equation}
 C_{\rm ref}=10^{-6}(4I+20O+5W_5+8W_1+0.2R).
\end{equation}
Across all models, the four challenges accounted for 3,930 million tokens and an estimated US\$2,589. Shared tasks and skill development accounted for a further 816 million tokens and an estimated US\$374. Actual charges were unavailable. These totals include method development, tests and restarts.

\clearpage
\section{Researcher supervision}\label{sec:key-prompts}\label{sec:supervision}
The researcher defined the observable, restricted access to reference results where appropriate and approved changes to the physical model. The agent selected programs, wrote missing analysis routines and proposed checks. Supplementary Table~\ref{tab:supervision} summarizes decisions that affected the scientific interpretation of each calculation.

\begin{table}[H]
\centering\small
\caption{Researcher input and subsequent calculations. The requests are condensed from the recorded exchanges.}\label{tab:supervision}
\setlength{\tabcolsep}{4pt}
\renewcommand{\arraystretch}{1.17}
\begin{tabularx}{\linewidth}{@{}>{\raggedright\arraybackslash}p{.18\linewidth}>{\raggedright\arraybackslash}p{.345\linewidth}>{\raggedright\arraybackslash}X@{}}
\toprule
\textbf{System} & \textbf{Researcher input} & \textbf{Agent action and scientific check} \\
\midrule
Cyclobutanone &
Allowed static spectra and instrument settings but withheld time-resolved results until all 30 trajectories had been launched. Approved the treatment of ground-state dissociation. &
Compared nine method and basis-set combinations. Calculated diffraction from the trajectories. Eight trajectories were resumed after the reference results were disclosed. \\
\midrule
N$_2$O &
Supplied the published study and its Supplement. Requested the nuclear coherence first and the photoelectron signal subsequently. &
Compared two propagation schemes and constructed the photoelectron yield. The test using a squared nuclear overlap followed inspection of the published trace. \\
\midrule
N$_2$ and cyclohexane &
Supplied the ePSproc example and requested a phase comparison and finer sampling near threshold. &
Reconstructed the N$_2$ cross section and compared angular delays at the 17 energies that passed the selection criteria in both codes. Calculated site-resolved and angle-integrated observables for cyclohexane. \\
\midrule
{\normalfont\itshape p}-Aminophenol &
Proposed aniline and phenol as reference compounds and specified fixed nuclei for the Raman calculation. &
Compared the parent spectra, retained the relative signs of the transition dipoles and calculated the response for several combinations of nitrogen and oxygen excitation. \\
\midrule
Ferricyanide &
Requested comparisons with measured absorption and RIXS spectra, a calculation with mobile water and predictions for both probe edges. &
Matched aqueous and bare-ion trajectories by initial conditions. Used the same state-specific spectra for both ensembles to isolate the contribution of population changes to transient absorption. \\
\bottomrule
\end{tabularx}
\end{table}

\clearpage
\setlength{\bibsep}{2pt plus 0.3pt}